\documentclass[a4paper,fleqn,usenatbib,useAMS]{mnras}

\usepackage{graphicx}	
\usepackage{amsmath}	
\usepackage{amssymb}	
\usepackage{multicol}        
\usepackage{bm}		
\usepackage{pdflscape}	
\usepackage[T1]{fontenc}
\usepackage{ae,aecompl}
\usepackage{newtxtext,newtxmath}
\usepackage{xcolor} 

\defcitealias{duguid_tidal_2020}{Paper I} 
\defcitealias{duguid_convective_2020}{Paper II} 

\title[Equilibrium tides and rotating convection]{Dissipation of equilibrium tidal flows due to their interaction with rotating convection}
\author[C. D. Duguid et al.]{
	Craig D. Duguid,$^{1,2,3}$\thanks{E-mail: craig.d.duguid@durham.ac.uk}
	Adrian J. Barker,$^{2}$\thanks{E-mail: A.J.Barker@leeds.ac.uk}
	C. A. Jones,$^{2,3}$
	and Laura K. Currie$^{1}$
	\\
	$^{1}$Department of Mathematical Sciences, Durham University, Upper Mountjoy Campus, Durham, DH1 3LE, UK\\
	$^{2}$School of Mathematics, University of Leeds, Leeds LS2 9JT, UK\\
	$^{3}$School of Mathematics, Statistics and Physics, Newcastle University, Newcastle Upon Tyne NE1 7RU, UK\\
}

\date{Accepted Nov 6 666. Received Nov 6 666; in original form Nov 6 666}
\pubyear{2026}

\begin{document}
\label{firstpage}
\pagerange{\pageref{firstpage}--\pageref{lastpage}}
\maketitle

\begin{abstract} 
	The dissipation of tidal energy due to interactions between equilibrium tides and convection is thought to be  important for producing spin and orbital evolution in stellar and planetary systems, particularly in systems involving giant stars. Over the past fifteen years, our understanding of these interactions has advanced significantly using both asymptotic theory and simulations. This body of work has shown that the effective viscosity ($\nu_E$) that describes the interaction between tidal and convective flows is reduced for fast tides, scaling with the inverse square of the ratio of the tidal ($\omega$) and convective ($\omega_c$) frequencies. An underexplored aspect is the influence of rotation. The effects of rapid rotation in modifying convective flows (such as those expected in giant planets or young stars) have been analysed, but the importance of rotation in modifying the tide-convection interaction itself remains poorly explored.  
	Here we study the interactions between a tidal-like shear flow and rotating convection in detail, using both hydrodynamical simulations and asymptotic theory. 
	We find that rotation can amplify or suppress the effective viscosity over the non-rotating value in different parts of parameter space. 
	Our asymptotic analysis demonstrates that, for fast tides, rotation modifies the interaction directly, beyond its influence on the convection, altering the magnitude of the effective viscosity; however, the interaction is robustly shown to still follow $\nu_E\propto (\omega_c/\omega)^2$ regardless of rotation.
	Our results suggest that equilibrium tides are probably ineffectively dissipated in main-sequence stars and giant planets, though they can still be dominant in giant stars. 
\end{abstract}


\section{Introduction}
Tidal interactions in short-period stellar and planetary systems are key to their spin and orbital evolution. 
For example, the shortest period hot Jupiters typically orbit faster than their stars rotate, and dissipation of the tidal flows inside the star can cause the planet's orbit to decay.
Indeed, the orbital decay of the hot Jupiter WASP-12b \citep[e.g.][]{Maciejewski2016,Maciejewski2018,yee_orbit_2019,patra_continuing_2020,leonardi_taste_2024,biswas_revisiting_2025,Ahmet2026} is likely to be driven by tidal dissipation inside the star WASP-12\footnote{While WASP-12b's orbital decay has been confirmed in multiple studies, other systems such as WASP-4b have been proposed to be decaying in some studies, and not in others, in a somewhat oscillatory manner with time \citep[e.g.][]{Bouma2019,bouma_wasp-4_2020,basturk_orbit_2025,winn_orbital_2025}.} \citep{Weinberg2017,Bailey2019,barker_tidal_2020,duguid_efficient_2024,Sun2025,golonka_planet_star_2026}, and more short period exoplanets on decaying orbits are expected to be found in the next few years \citep[e.g.][]{barker_tidal_2020,ivshina_tess_2022,sodickson_search_2025,Lazovik2026}.
For another application of tides, the circularisation of close stellar binaries, such as those containing a solar-type and another low-mass star \citep[e.g.][]{Meibom2005,Triaud2017,Nine2020,B2022,zanazzi_tale_2022,penev_comprehensive_2022,bashi_features_2023}, or those containing an evolved star 
\citep[e.g.][]{VerbuntPhinney1995,beck_testing_2018,price_whelan_binary_2018,Dewberry2025}, is expected to result from tidal interactions between the stars. 
The rate of tidal evolution in these systems is governed by the efficiency with which the tidal energy is dissipated within the relevant astrophysical objects. 
Consequently, obtaining a sufficient physical understanding of dissipation mechanisms that allow quantitative predictions of tidally driven spin and orbital evolution (and energy deposition) is essential for elucidating modern astrophysical observations \citep[and is necessary for e.g. binary population synthesis,][]{kapil_modern_2026}.

The fluid dynamical response of an astrophysical object to tidal forcing is classically decomposed into the equilibrium (non-wavelike) tide, which consists of a large scale deformation and the associated flow, and the dynamical (wavelike) tide, which consists primarily of various flavours of waves \citep{souchay_tides_2013,ogilvie_tidal_2014,barker_tidal_2025}.
Each of these is thought to be dissipated via a variety of mechanisms. In this work we focus on the primary dissipation mechanism within stellar interiors thought to be relevant for the equilibrium tide, namely, the interaction between this large scale tidal flow and turbulent convection. This mechanism is of particular interest for stars with deep convective envelopes, such as main sequence stars of solar mass or lower mass and evolved stars (e.g. red giants). The interaction is usually thought to act like a turbulent (eddy) viscosity\footnote{It should be highlighted, that despite this mechanism being equated to a `viscosity' it should really be thought of as an energy transfer between the tidal flow and convection. As such, unlike a molecular viscosity which must always be a positive quantity, the turbulent viscosity can be positive or negative depending on if the convection extracts or injects (respectively) energy from the large scale tidal flow \citep{ogilvie_interaction_2012,duguid_tidal_2020,duguid_convective_2020}.} where the turbulent convective motion damps (or extracts energy from) the large scale tidal flow
\citep[e.g.][]{zahn_les_1966,zahn_tidal_1977,goldreich_turbulent_1977,ogilvie_tidal_2014,duguid_uence_nodate}.

It has long been recognised that the effective viscosity $\nu_E$ due to the interaction between the equilibrium tidal flow and convection should be expected to depend on the tidal frequency $\omega$. This is particularly thought to be the case when it exceeds the relevant convective frequency $\omega_c$, which is an inverse measure of the turnover timescale of a convective eddy. \cite{zahn_les_1966} proposed, using heuristic mixing-length theory (MLT) arguments, that when $\omega > \omega_c$ the effective viscosity would behave like $\nu_E \propto (\omega/\omega_c)^{-1}$, while \cite{goldreich_turbulent_1977} independently proposed, by considering that turbulent convection was Kolmogorov-like and similarly using phenomenological arguments, that $\nu_E \propto (\omega/\omega_c)^{-2}$. Much recent work has been done exploring this problem using hydrodynamic numerical simulations. The consensus that has emerged is that $\nu_E \propto (\omega/\omega_c)^{-2}$ for fast tides when $\omega\gg \omega_c$ \citep{ogilvie_interaction_2012,braviner_stellar_2015,duguid_tidal_2020,duguid_convective_2020,vidal_efficiency_2020,vidal_turbulent_2020}. This means that this mechanism is likely to be strongly inhibited for fast tides, which is often the relevant regime in applications (e.g.~the closest hot Jupiters orbit their stars in only one day, whereas the stellar convective period deep down in the convection zone is approximately a month). Given such a strong reduction this mechanism struggles to explain tidally induced spin or orbital evolution for systems on short period orbits in the fast-tides regime \citep[see also][]{GoodmanOh1997}, except perhaps in evolved stars. However, \cite{duguid_convective_2020} observed a new frequency-dependent regime for $\omega \lesssim \mathcal{O}(\omega_c)$, which is characterised by $\nu_E\propto (\omega/\omega_c)^{-1/2}$. 
This `intermediate' regime was also tenuously observed in global simulations by \cite{vidal_efficiency_2020,vidal_turbulent_2020}, albeit with slightly different power laws varying between -0.6 and -1. It was found in \cite{duguid_convective_2020} that this intermediate regime transitioned into a frequency independent regime when $\omega/\omega_c \lesssim 10^{-2}$, and that the resulting effective viscosity was approximately a factor of 15 larger than what would be predicted by crude mixing-length theory arguments. This result could have important consequences for observations of evolved stars \citep{VerbuntPhinney1995,beck_testing_2018,price_whelan_binary_2018}, the ultimate fate of the Earth \citep{Rasio1996,mustill_foretellings_2012,Esseld2026}, and predictions for the number of exoplanets GAIA will observe around white dwarf stars \citep{sanderson_can_2022}, where previous work may have underestimated the tidal dissipation resulting from this mechanism.

One aspect that has received little attention in studies of this problem so far is the fact that all stars and planets rotate, and it is well known that rotation influences the nature of convection \citep[e.g.][]{chandrasekhar_hydrodynamic_2013} but its influence on tidal flows has been relatively unexplored. Rotation is found to be particularly important when the convective Rossby number (the ratio of the rotation period to the convective timescale) is sufficiently small \citep[such as in regimes where rotating mixing-length theory may be applicable, e.g.][which is a diffusion-free theory for convective turbulence that might describe convection in stars and planets]{stevenson_turbulent_1979,barker_theory_2014,Augustson2019,currie_convection_2020,Aurnou2020}.
The idealised global simulations of \cite{vidal_efficiency_2020} incorporated slow rotation in this problem for the first time, but the effects of rotation on the tide-convection interaction more generally, particularly when it is not slow and might considerably affect convection, have not yet been explored in detail. 
The effects of more rapid rotation have begun to be explored by \citet{mathis_impact_2016}, \citet{de_vries_interactions_2023,devries_tidal_2023} and \citet{fuller_excitation_2026}. 
The studies by de Vries et al. focus on the interaction between rotating convection and elliptical (tidal) flows, particularly in regimes where the tidal amplitude was large enough to excite the so-called elliptical instability, which is another mechanism for extracting energy from large scale tidal flows. Their findings are generally in good agreement with the three regimes (low, intermediate, and high frequency) found in the non-rotating simulations of \cite{duguid_convective_2020}. In \cite{devries_tidal_2023} they assumed that rotation influences the effective viscosity acting on tidal flows only through its influence on convection \citep[][]{barker_theory_2014,mathis_impact_2016}. 
However, there were some subtle hints of discrepancies between their evaluations of the effective viscosity from simulations and analytical predictions from rotating mixing length theory. 
This suggests that rotation could also influence the interaction between convection and tidal flows on a more fundamental level that was not accounted for in the (non-rotating) MLT arguments of \cite{zahn_les_1966} or those of \cite{goldreich_turbulent_1977}.

The later study of \cite{fuller_excitation_2026} focussed on the damping of oscillation modes in giant planets. 
Using scaling arguments, \cite{fuller_excitation_2026} showed analytically that in the high frequency regime the effective viscosity scaling in the presence of rotation should recover the \cite{goldreich_turbulent_1977} result $\nu_E \propto (\omega/\omega_c)^{-2}$.
At the same time, they agree with \cite{duguid_tidal_2020,duguid_convective_2020} that the energetically dominant eddies (those on the largest scales) should be the primary contributors to the effective viscosity, not the eddies that are resonant with the shear period, as was assumed by \cite{goldreich_turbulent_1977}.
Both \cite{devries_tidal_2023} and \cite{fuller_excitation_2026} also argued theoretically that under rotating mixing length theory, the effective viscosity should be the same in rotating and non-rotating cases in the fast tides regime. These arguments all assume that rotation influences the effective viscosity only through its influence on the convection, and not through the interaction between the convection and the tidal flow itself.
These predictions are also specific to the high frequency regime, and cannot inform us about the low and intermediate frequency regimes.
Finally, they have not yet been compared with fully nonlinear numerical simulations.

An important result from analysis of the simulations in \cite{duguid_convective_2020} is that they called into question the basic assumptions that have been used to obtain the (crude) phenomenological predictions of \cite{zahn_les_1966} and \cite{goldreich_turbulent_1977}. Their results suggest that the prior phenomenological arguments hypothesising a reduction in the effective viscosity for fast tides may not be valid \cite[despite superficial agreement in the numerically-obtained scaling laws with those of][]{goldreich_turbulent_1977}, and the picture may not be so simple as those arguments suggest. It has been shown analytically (and verified numerically) that convection responds visco-elastically to tidal forcing for fast tides \citep{ogilvie_interaction_2012,braviner_stellar_2015,duguid_tidal_2020}, with a dominant elastic component and a weaker viscous one, but many aspects of the physical understanding of how convection interacts with an 
oscillatory tidal flow remain poorly understood. Given that all planets and stars rotate, this leaves us with the important question of how this interaction is altered by rotation (if at all), and particularly whether there are any effects beyond how the rotation influences the convection.

In this paper, we will explore the effective viscosity arising from the interaction between a tidal-like oscillatory shear flow and convection, building upon our previous work \citep{duguid_tidal_2020,duguid_convective_2020} with the inclusion of rotation. Our primary objective is to make a qualitative assessment of whether rotation alters the interaction, and also to determine quantitatively how rotation affects the resulting effective viscosity.

The plan for this paper is as follows. 
In Section~\ref{section_model} we describe the model used in this investigation. 
In Section~\ref{section_flow}, we describe the resulting flow in our simulations and compare with predictions using rotating mixing length theory. 
Section~\ref{section_rotational_dependence} constitutes our main results, which are broken into two parts. 
In the first part, we assess the influence of rotation on the scaling law for the frequency dependence of the effective viscosity. 
In the second part, we explore the rotational dependence of the magnitude of the effective viscosity. 
In Section~\ref{appendix_extension_of_ol2012}, building on previous asymptotic analysis \citep{ogilvie_interaction_2012,duguid_tidal_2020}, we perform a complementary multi-scale asymptotic analysis to include rotation within the high frequency regime. 
The results obtained using this asymptotic approach are compared with those from our numerical simulations.
Finally, in Section~\ref{section_conclusions} we discuss the astrophysical importance of these results.

\section{Model setup}\label{section_model}

This work directly extends our previous investigations, \cite{duguid_tidal_2020,duguid_convective_2020} (henceforth \citetalias{duguid_tidal_2020,duguid_convective_2020}, respectively), to include the influence of rotation. As such, in the interests of brevity, we will summarise our methodology here with a focus on the inclusion of rotation (see \citetalias{duguid_tidal_2020,duguid_convective_2020} for further details).

\begin{figure}
	\includegraphics[width=\columnwidth]{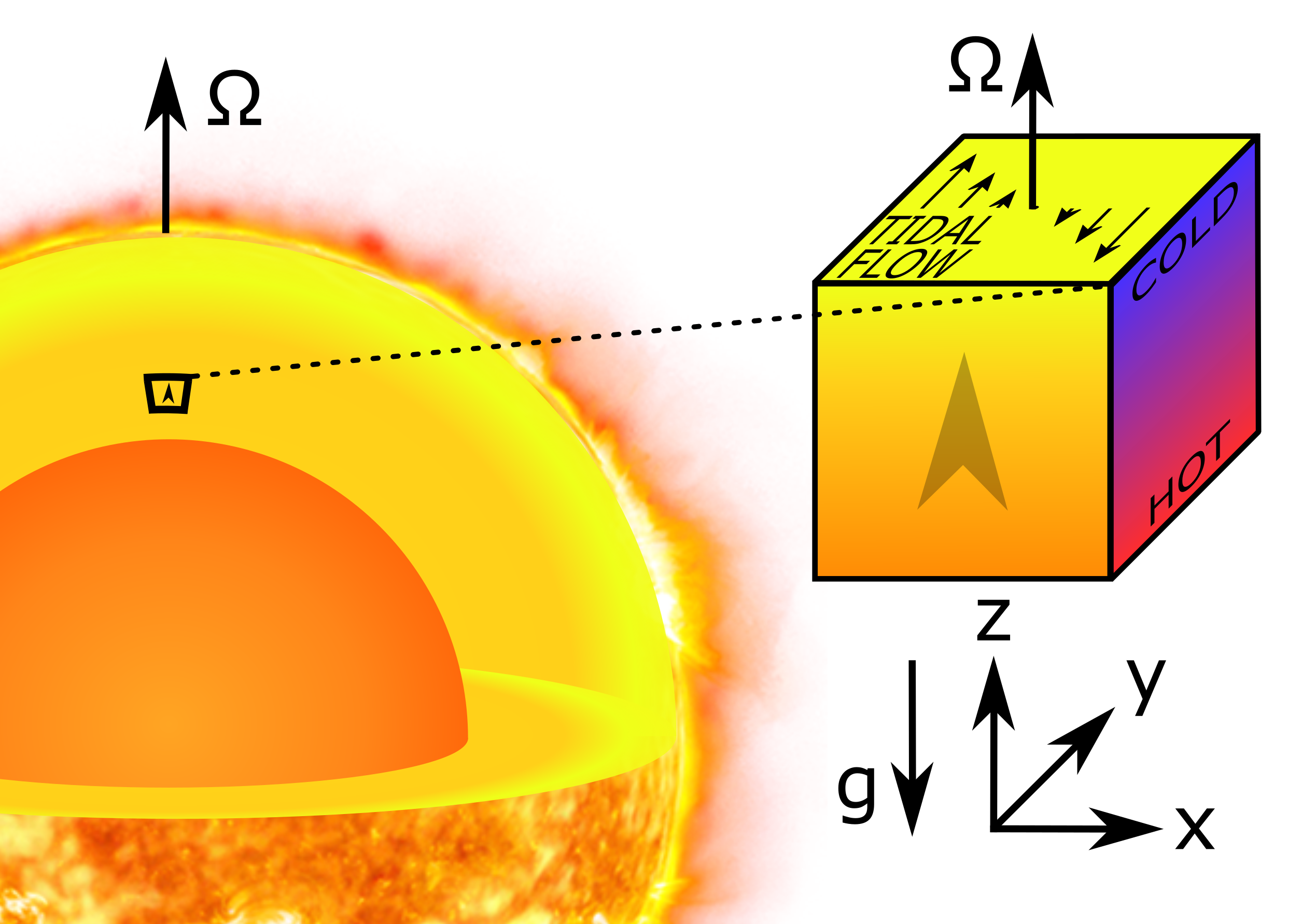}
	\caption{Local Cartesian model to study the interaction between tidal flows and rotating convection in the polar regions of a star or planet. The tidal flow is modelled as an oscillatory shear flow in $y$ that varies linearly in $x$, which represents one component of the large-scale non-wave-like (equilibrium) tidal flow in a star (or planet). The local vertical direction is $z$ with gravity pointing down. The rotation axis is directed in the $z$ direction.}
	\label{fig_box_model}
\end{figure}

We consider a small Cartesian patch of the convective envelope of a star (or giant planet), a schematic of which can be seen in Fig.~\ref{fig_box_model} for a Sun-like star. 
The coordinate system and domain are defined by $x\in\{0,L_x d\}$, $y\in\{0,L_y d\}$, and $z\in\{0, d\}$, where $z$ is the local radial coordinate increasing (radially) outward, and $d$ is the layer depth, as shown in Fig.~\ref{fig_box_model}. 
We adopt the Boussinesq approximation \citep[such that the fluid is incompressible,][]{spiegel_boussinesq_1960} and the classical rotating Rayleigh-B\'{e}nard setup \citep[e.g.][]{chandrasekhar_hydrodynamic_2013}. This means that we are strictly assuming a domain depth $d$ that is significantly smaller than a pressure (or density) scale height.
In practice we solve the non-dimensional system of equations with $d$ as our unit of length and adopt the thermal timescale, $d^2/\kappa$, where $\kappa$ is the (constant) thermal diffusivity, as our unit of time.
However, it is useful in the interpretation of our results to re-scale to the convective (`free-fall') time, $\omega_c^{-1}$ where $\omega_c$ is the convective frequency which we define shortly.

We are primarily interested in a linear tides regime where the tidal deformation is assumed to be small\footnote{This means we are neglecting nonlinear effects such as the elliptical instability \citep{barker_non-linear_2016,devries_tidal_2023}.}. 
This allows us to focus our study on a single component of the full equilibrium tidal flow, which we impose as a background oscillatory shear flow\footnote{Within the Boussinesq approximation, the domain is small compared with the scale height. Since tidal flows vary predominantly on global scales, they can be well approximated locally by a uniform shear.} \citep[similar to][]{ogilvie_interaction_2012} of the form
\begin{align}\label{maths_shear}
	\boldsymbol{u}_0 = a_0 \omega x \cos(\omega t) \boldsymbol{e}_y \,,
\end{align}
where $a_0$ is the amplitude of the tidal displacement and $\omega$ is the tidal frequency. 
For a circular and aligned orbit of a secondary body, the relevant tidal frequency (for ``asynchronous tides'', \citealt{ogilvie_tidal_2014}) would be
\begin{align}
	\omega = 2(\Omega_\text{o} - \Omega),
\end{align} 
where $\Omega_\text{o}$ is the orbital frequency and $\Omega$ is the spin frequency of the primary. 
On the other hand, when considering tidal circularisation of the eccentric orbit of a synchronously rotating star or planet, for example, the relevant tidal frequency would be $\omega=\Omega_\text{o}$. 
While other tidal problems may involve different frequencies \citep[e.g.][]{ogilvie_tidal_2014,barker_tidal_2025}, in the present work we choose to vary $\omega$.
When rotation is included, we work in the frame rotating with constant angular velocity $\Omega$. 
For simplicity we ignore any latitudinal dependence of the Coriolis parameter and consider a vertical rotation vector, as is relevant for describing the polar regions of a star or planet. Incorporating latitudinal dependence can excite mean flows \citep[e.g.][]{hathaway_three-dimensional_1983, novi2019, currie_convection_2020} that would further complicate the analysis (it is also unclear whether these mean flows found in local simulations would be representative of those in global geometry, and we wish to avoid this uncertainty in the current study). 
The rotation vector is then defined as $\boldsymbol{\Omega} = \Omega(0,0,1)$.

In practice we solve for the perturbed velocity $\boldsymbol{u}$ about our prescribed background (tidal) flow $\boldsymbol{u}_0$, where the total velocity is then $\boldsymbol{u}^\ast = \boldsymbol{u} + \boldsymbol{u}_0$. 
For computational simplicity and for the cleanest analysis, we assume the background flow is maintained by the tidal forcing and thus prescribe $\boldsymbol{u}_0$ rather than solve the evolution equation for it.
The evolution of the velocity perturbation is then coupled to a thermal energy equation for the temperature perturbation $\theta$. 
In order to satisfy the $x$-linearity of $\boldsymbol{u}_0$, all variables adopt shearing-periodic boundary conditions in $x$ with standard periodic conditions in $y$ (using a shearing wave decomposition; for further details of the shearing box model see e.g. \citetalias{duguid_tidal_2020}).
The upper and lower bounding surfaces are assumed to be impermeable and stress-free for the velocity and fixed temperature (i.e.~vanishing temperature perturbation).
As such, the non-dimensional system of nonlinear equations governing the evolution of velocity $\boldsymbol{u}=(u_x,u_y,u_z)$ and temperature $\theta$ perturbations, along with the associated boundary conditions, are  
\begin{subequations}
	\begin{align}
		&	\dfrac{\partial \boldsymbol{u}}{\partial t} + \boldsymbol{u}\cdot\nabla\boldsymbol{u} + \boldsymbol{u}_0 \cdot \nabla \boldsymbol{u} + \boldsymbol{u} \cdot \nabla \boldsymbol{u}_0 \nonumber \\
		& \quad\quad\quad	\quad\quad= -\nabla P + \mathrm{Ra}\,\mathrm{Pr} \theta \boldsymbol{e}_z + \mathrm{Pr}\, \nabla^2 \boldsymbol{u} - \frac{\text{Pr}}{\text{Ek}} \boldsymbol{e}_z \times  \boldsymbol{u}\,, \\
		&	\dfrac{\partial \theta}{\partial t} + \boldsymbol{u} \cdot \nabla \theta + \boldsymbol{u}_0 \cdot \nabla \theta = u_z + \nabla^2 \theta \,, \\
		&	\nabla \cdot \boldsymbol{u}=0 \,,  \\
		& u_z = \theta = \partial_z u_x = \partial_z u_y = 0 \quad \text{ on } \quad z = 0 \text{ and } z=1 \,, \label{maths_boundary_conditions}
	\end{align}
\end{subequations}
where $P$ is the pressure. 
The governing equations include three non-dimensional parameters 
\begin{align}\label{maths_nondimensional_parameters}
	\mathrm{Ra}=\frac{-N^2 d^4}{\nu \kappa}\,, \quad \mathrm{Pr}=\frac{\nu}{\kappa} \,, \quad \mathrm{Ek} = \frac{\nu}{2 \Omega d^2} \,,
\end{align}
where $N$ is the Brunt--V\"ais\"al\"a (buoyancy) frequency and $\nu$ is the (constant) molecular viscosity. 
These parameters are the Rayleigh (the ratio of buoyancy forces that drive convection to the damping effects of viscous and thermal diffusion), Prandtl (the ratio of viscous to thermal diffusivities), and Ekman (the ratio of viscous to Coriolis forces) numbers, respectively.
The latter of these, which is new to our model compared to \citetalias{duguid_tidal_2020,duguid_convective_2020}, parametrises the importance of rotation relative to viscous diffusion, with lower $\mathrm{Ek}$ to be interpreted as a more rotationally-constrained system.
It is also useful to define an input convective Rossby number,
\begin{align}
	\text{Ro} = \mathrm{Ek} \sqrt{\frac{\mathrm{Ra}}{\mathrm{Pr}}}\,,
\end{align}
which is a measure of the ratio of buoyancy to Coriolis forces.
When $\text{Ro} \ll 1$ the convection is likely to be rotationally constrained and rotating mixing-length theory \citep[e.g.][]{stevenson_turbulent_1979} might be applicable.

It is also useful to introduce a convective frequency and convective velocity, which we define as
\begin{align}\label{maths_convective_frequency_velocity}
	\omega_c = \frac{\bar{u}_z^\text{rms}}{\lambda_\bullet} \,, \quad \text{where} \quad u_z^\text{rms} = \sqrt{\langle u_z^2 \rangle}\,,
\end{align}
where $\langle \bullet \rangle$ denotes volume averaging, $\bar{\bullet}$ denotes time averaging, $\lambda_\bullet$ is the dominant length-scale of the convection, and $u_z^\text{rms}$ denotes the root mean square (rms) of the vertical velocity.
We take the vertical velocity as representative of the convective velocity for several reasons.
First, it is the vertical velocity that carries the convective heat flux, and hence the velocity predicted by (rotating) mixing length theory \citep{stevenson_turbulent_1979,barker_theory_2014}.
Second, rapidly rotating convection in periodic Cartesian domains tends to form large-scale vortices, which are approximately invariant along the rotation axis and dominate the horizontal velocity, while contributing little to the vertical velocity \citep{guervilly_large_scale_2014,favier_inverse_2014,rubio_upscale_2014,guervilly_jets_2017,CurrieTobias2020}.
Finally, while only the horizontal velocity components contribute to the Reynolds stress that damps the imposed shear (see equations~\ref{maths_effective_viscosity} and \ref{maths_reynolds_stress}), in rapidly rotating convection the horizontal and vertical convective velocities are of the same order \citep{Sprague2006,Julien2012}, so that $u_z$ provides a reasonable measure for the convective velocity that is not dominated by non-convective phenomena (e.g. large-scale vortices, or the shear itself).
Indeed, we find that $u_z^\text{rms}$ is well converged between simulations at fixed parameters, whereas for the more slowly rotating cases (Ek $\gtrsim 0.05$) the horizontal rms velocities vary by up to a factor of 2--3 between simulations with the same Ekman number.
In previous non-rotating work (\citetalias{duguid_tidal_2020,duguid_convective_2020}) the length-scale was assumed to be the vertical one,  $\lambda_\bullet = d= 1$.
While this is reasonable for non-rotating convection, for sufficiently rapid rotation the convective eddies become elongated along the rotation axis.
As such, following \cite{barker_theory_2014,currie_convection_2020,devries_tidal_2023}, we adopt $\lambda_\bullet$ as a horizontal length-scale evaluated from the heat flux spectrum.
The methodology for the evaluation of $\lambda_\bullet$ will be detailed shortly.
In line with previous work (\citetalias{duguid_tidal_2020,duguid_convective_2020}) we will interpret our results in terms of a scaled shear frequency $\omega/\omega_c$ (which can thought of as a Strouhal number). 
Scaling by the convective frequency means that when $\omega/\omega_c = 1$, the tidal forcing has the same frequency as the (energetically dominant) convective eddies, which defines the transition between the fast ($\omega/\omega_c \gg 1$) and slow ($\omega/\omega_c \ll 1$) tide regimes. 
Of course, the convection itself, particularly in turbulent regimes, will typically involve a wide range of frequencies, though this is a measure of the frequency associated with the energetically dominant eddies, which is probably the most important one (e.g.~\citetalias{duguid_convective_2020}).

We will also find it useful to interpret our results with the scaled rotation rate $\Omega/\omega_c$.
While we could in principle scale the rotation rate by the shear frequency, scaling by the convective frequency is more natural given that this then defines a dynamical Rossby number.
Given the dynamical Rossby number is evaluated from the flow solution, this is not the same as the input Rossby number which is defined from the input parameters.
While $\omega/\omega_c$ provides a measure for when the timescale of the shear is shorter/longer than that of the convection, the dynamical Rossby number provides a measure for when the timescale of the rotation is shorter/longer than that of the convection, thus defining high frequency and rapidly rotating regimes.
Given their physical interpretation, throughout this paper we will refer to these two quantities as the scaled shear frequency denoted by $\omega/\omega_c$ and the scaled rotation frequency denoted by $\Omega/\omega_c$, as opposed to a Strouhal and dynamical Rossby number.

We solve our system numerically using a modified version of the Cartesian pseudo-spectral code SNOOPY (\citealt{Lesur2005,lesur_angular_2010}; \citetalias{duguid_tidal_2020}).
The input parameters are the squared buoyancy frequency $N^2$, $\nu$, $\kappa$, and $\Omega$, rather than the non-dimensional parameters defined in equations~\ref{maths_nondimensional_parameters}, though it is straightforward to obtain these when the above parameters have been specified.

\subsection{Parameter survey}\label{section_parameter_survey}

It is well known that rotation inhibits Boussinesq convection, thus influencing the underlying convective flow \citep{chandrasekhar_hydrodynamic_2013}.
In particular, with increasing rotation rate the critical Rayleigh number required for the linear onset of convection increases, the horizontal length-scales of convective motions decrease (both in linear theory and in numerical simulations), and the vertical (convective) velocity decreases. 
As such, parameters must be carefully chosen so as to make meaningful comparisons between rotating cases and with prior non-rotating results. 
To make direct comparisons with previous work simpler, we fix some of the parameters. 
The Prandtl number is fixed to $\mathrm{Pr}=1$, rather than the much smaller values expected in stellar or planetary interiors, as previous work has suggested that the Prandtl number 
does not significantly modify the magnitude of the effective viscosity (when appropriately scaled using the convective velocity and length-scale) or its
frequency dependence\footnote{A brief exploration into the effects of varying the Prandtl number was presented in \citetalias{duguid_tidal_2020}.}, which are of primary importance. Since our simulation input parameters are the quantities that make up our non-dimensional parameters (equations~\ref{maths_nondimensional_parameters}), to set $\mathrm{Pr}=1$ we choose $\nu = 1$ and $\kappa = 1$.
As such, any variation in the Ekman number can be interpreted as a variation in the rotation rate $\Omega$ rather than as a variation in the diffusivity $\nu$.
As in previous work, we fix the shear amplitude to $a_0 = 0.05$, in an attempt to remain within the linear tides regime ($a_0\ll 1$). 
We fix the strength of convective driving while varying the rotation rate by defining a scaled Rayleigh number $\text{R}$ that parametrises the supercriticality of the convection, defined by
\begin{align}
	\text{R} = \frac{\text{Ra}}{\text{Ra}_c}\,,
\end{align}
where $\text{Ra}$ is the Rayleigh number for the simulation (an input parameter) and $\text{Ra}_c$ is the critical Rayleigh number for the onset of convection in the absence of any shear flow (which can be determined theoretically, and depends on $\mathrm{Ek})$.
Given the assumption of small amplitude shear flow, we do not expect the shear to significantly change $\text{Ra}_c$.
We can then choose $\text{Ek}$, quantifying the rotation rate, compute the length-scale of the fastest growing mode $l$ as well as $\text{Ra}_c$, then compute the required $\text{Ra}$ for the chosen $R$ \citep[see e.g.~][]{chandrasekhar_hydrodynamic_2013}.
In this work, we will primarily focus on $\mathrm{R} = 2$ 
and explore various values for the shear frequency $\omega$ and rotation rate (by varying the Ekman number).
We have performed some simulations with $\mathrm{R}=10$ that are briefly reported on in Appendix~\ref{appendix_largerR} for comparison with the results of \S~\ref{section_rotation_dependence}.

While artificially constraining the convection by using a small horizontal domain has been an effective approach in elucidating the underlying physics (\citetalias{duguid_tidal_2020}), in the present work we are specifically concerned with determining the dependence of the effective viscosity on the rotation.
Indeed, in \citetalias{duguid_convective_2020} it was observed that the frequency dependence of the scaled effective viscosity only emerged when the domain size was large enough to sufficiently resolve the energetically dominant convective modes. 
In contrast, \citetalias{duguid_convective_2020} did not find the high frequency regime particularly sensitive to the domain size, and even domain sizes too small to resolve the intermediate regime were convergent with larger domains in this high frequency regime.
As such, to ensure the dominant convective modes fit comfortably within the domain, while also keeping the domain size small enough to make the problem computationally tractable, for the high frequency regime we use a domain size of $L \gtrsim 2$ where $L$ is defined as $L = L_x / l$ and $l$ is the length-scale associated with the fastest growing linear mode (of the conduction state).
In practice for all simulations we round up to the nearest whole $L_x$ when $L_x \geq 1$ or when $L_x<1$ we round up to the nearest significant decimal place to ensure the domain size is at least $L$ times larger than the fastest growing mode wavelength, $l$.
For the intermediate frequency regime (as well as the tenuous low frequency regime cases), we have found that for $\mathrm{Ek} \leq 0.5$ domains of size $L \gtrsim 2$ are sufficient to resolve the intermediate regime scaling of the effective viscosity.
For $\mathrm{Ek} \geq 5$ much larger domain sizes with $L \gtrsim 4$ are required.
The most important aspects of our domain size convergence study can be found in Appendix~\ref{appendix_domain_size}.

We will also make use of the data from the previous non-rotating simulations of \citetalias{duguid_tidal_2020,duguid_convective_2020}.
These non-rotating cases consist of $R=2$ cases in domains with $L \gtrsim 4$ ($L_x = L_y > 12$) which was found to adequately resolve the power law dependence of the intermediate regime on the shear frequency.
Some of the non-rotating cases taken from \citetalias{duguid_tidal_2020,duguid_convective_2020} have tidal displacement amplitudes, $a_0 \in\{0.5,1\}$, in low frequency cases; however, this was not found to affect the results.

Further details of our suite of simulations are listed in Appendix~\ref{appendix_simulation_parameters}.

\section{Analysis of the convective flows}\label{section_flow}

We begin our investigation with a discussion of the resulting flow in our simulations and make qualitative and quantitative
comparisons with rotating mixing-length theory (RMLT).
In particular, we are interested in the convective velocities and length-scales of the convection, both of which are relevant for the evaluation of the effective viscosity.
Under RMLT for a Boussinesq fluid, the dominant horizontal length of the convective motions scales, in our non-dimensional units, as \citep[e.g.][]{stevenson_turbulent_1979,Jones2007,barker_theory_2014,Aurnou2020,vasil_rotation_2021,devries_tidal_2023}
\begin{align}
	\lambda {\sim} \frac{\mathrm{Ra}^{1/2} \, \mathrm{Ek}}{\mathrm{Pr}^{1/2}} \,.
\end{align}
Note that this is a diffusion-free scaling, which is obfuscated by its representation using these non-dimensional numbers. 
Since we fix our supercriticality $R=2$, and the critical Rayleigh number for the onset of (rapidly) rotating convection scales as $\text{Ek}^{-4/3}$ \citep{chandrasekhar_hydrodynamic_2013}, we have
\begin{align}\label{maths_Ra_Ek_scaling}
	\mathrm{Ra}{\sim} \mathrm{Ra}_c {\sim} \mathrm{Ek}^{-4/3}\,,
\end{align} 
for our set-up the length scales as
\begin{align}\label{maths_RMLT_lengthscale}
	\lambda {\sim} \frac{\mathrm{Ek}^{1/3}}{\mathrm{Pr}^{1/2}} \,.
\end{align}
Similarly, we can write the scaling for the convective velocity as 
\begin{align}\label{maths_RMLT_velocity}
	u_z {\sim} \mathrm{R}\, \mathrm{Ra}_c \, \mathrm{Ek} {\sim} \mathrm{R}\, \mathrm{Ek}^{-1/3}\,.
\end{align}
Note once again that this is a diffusion-free scaling in our units.

\begin{figure*}
	\includegraphics[width=2\columnwidth]{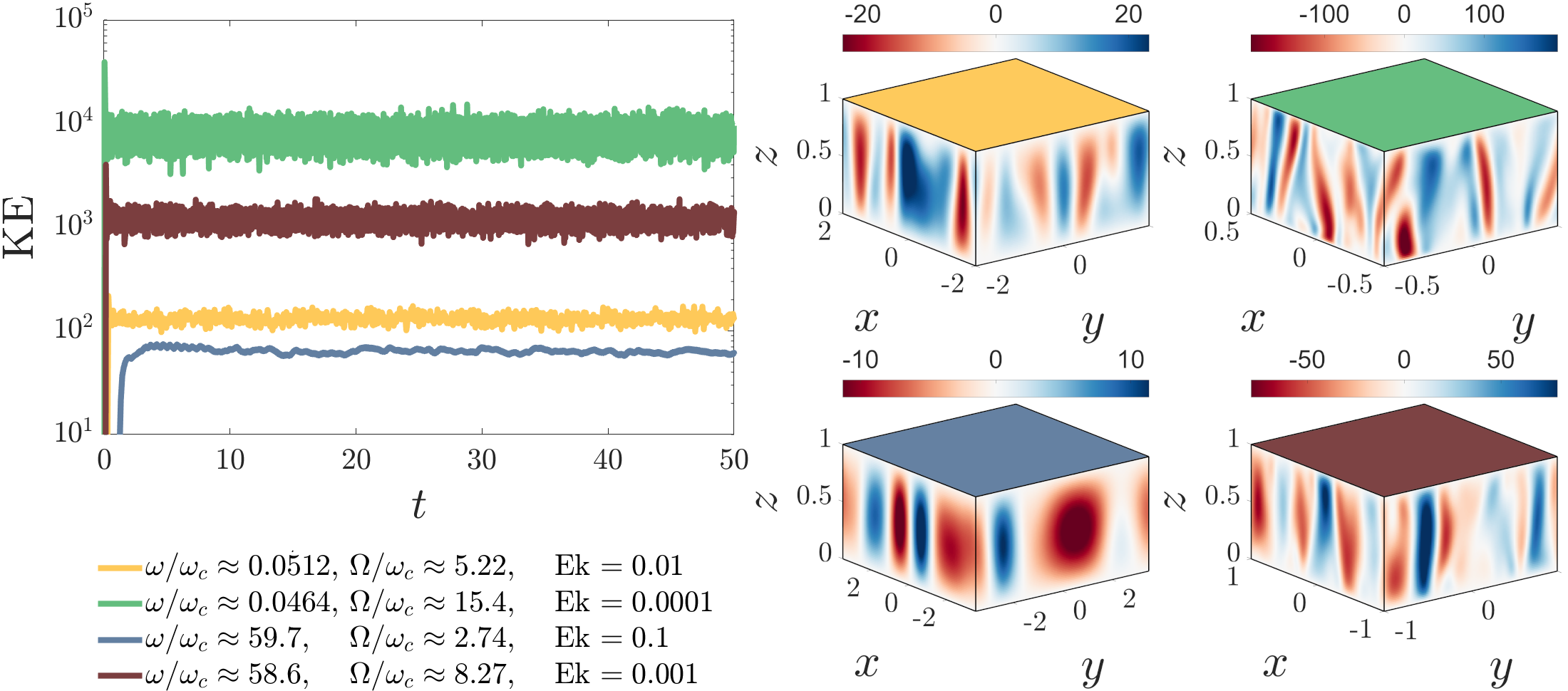}
	\caption{Vertical velocity for cases with low tidal frequency on the top ($\omega/\omega_c \approx 0.05$) and high tidal frequency on the bottom ($\omega/\omega_c \approx 59$). Left are slow rotators with $\mathrm{Ek}\in\{0.01,0.1\}$ (top and bottom left, respectively) and on the right are rapid rotators with $\mathrm{Ek}\in\{10^{-4}, 10^{-3}\}$ (top and bottom right, respectively). The horizontal extent of each domain is chosen to fit the dominant convective modes, so the domain sizes differ between cases, $L_x = L_y \in \{4, 1, 7, 2\}$ (yellow, green, blue, and brown respectively). For clarity all panels are plotted with the same aspect ratio.
We also show time series of the kinetic energy for each case (denoted by the colours). We report the scaled rotational frequency $\Omega/\omega_c$ in the legend and report the associated Rossby numbers for the given Ekman numbers in Appendix~\ref{appendix_simulation_parameters}.  }
	\label{figure_flowplots}
\end{figure*}

Examples of snapshots in time of the vertical velocity for rapidly rotating ($\mathrm{Ek} \lesssim 0.01$) and slowly rotating ($\mathrm{Ek} \gtrsim 0.01$) cases in the high ($\omega/\omega_c > 1$) and intermediate/low ($\omega/\omega_c < 1$) frequency regimes can be seen in Fig.~\ref{figure_flowplots}. 
We also report the scaled rotation frequency $\Omega/\omega_c$ associated with each of the simulations.
Despite the modest supercriticality, with $\mathrm{R}=2$, we find that the resulting flows are
time-dependent, and consisting of numerous convective modes.
This is consistent with the larger domain sizes for the same supercriticality in \citetalias{duguid_convective_2020}, but different from the steady modes found in the smaller domains (without rotation) of \citetalias{duguid_tidal_2020}.
With increasing rotation rate, the flow becomes increasingly chaotic with more convective modes excited within the domain.
Time series of the volume-integrated kinetic energy for our representative cases (Fig.~\ref{figure_flowplots}) highlight the time variability of the convective flow.
It is consistent across all simulations performed that the convection reaches a statistically steady state after a short linear growth phase.
We ensure that all calculations of the effective viscosity (or other volume-integrated quantities) neglect the initial linear growth phase of the convection. This ensures all time integrated or averaged quantities are calculated only over the statistically steady state of the simulations, which is essential for correct computation of key quantities.

It is worth briefly noting that the effects of the shear are manifested only in the flow statistics. 
That is, given two convective solutions with different shear frequencies, the resulting flow is visually indistinguishable. This is understandable as the tidal amplitude $a_0 = 0.05$ is at least two orders of magnitude smaller than the typical flow velocities. As such, it is not possible to interpret any differences in the snapshots in Fig.~\ref{figure_flowplots} due to differences in shear frequency. 

\begin{figure}
	\includegraphics[width=1\columnwidth]{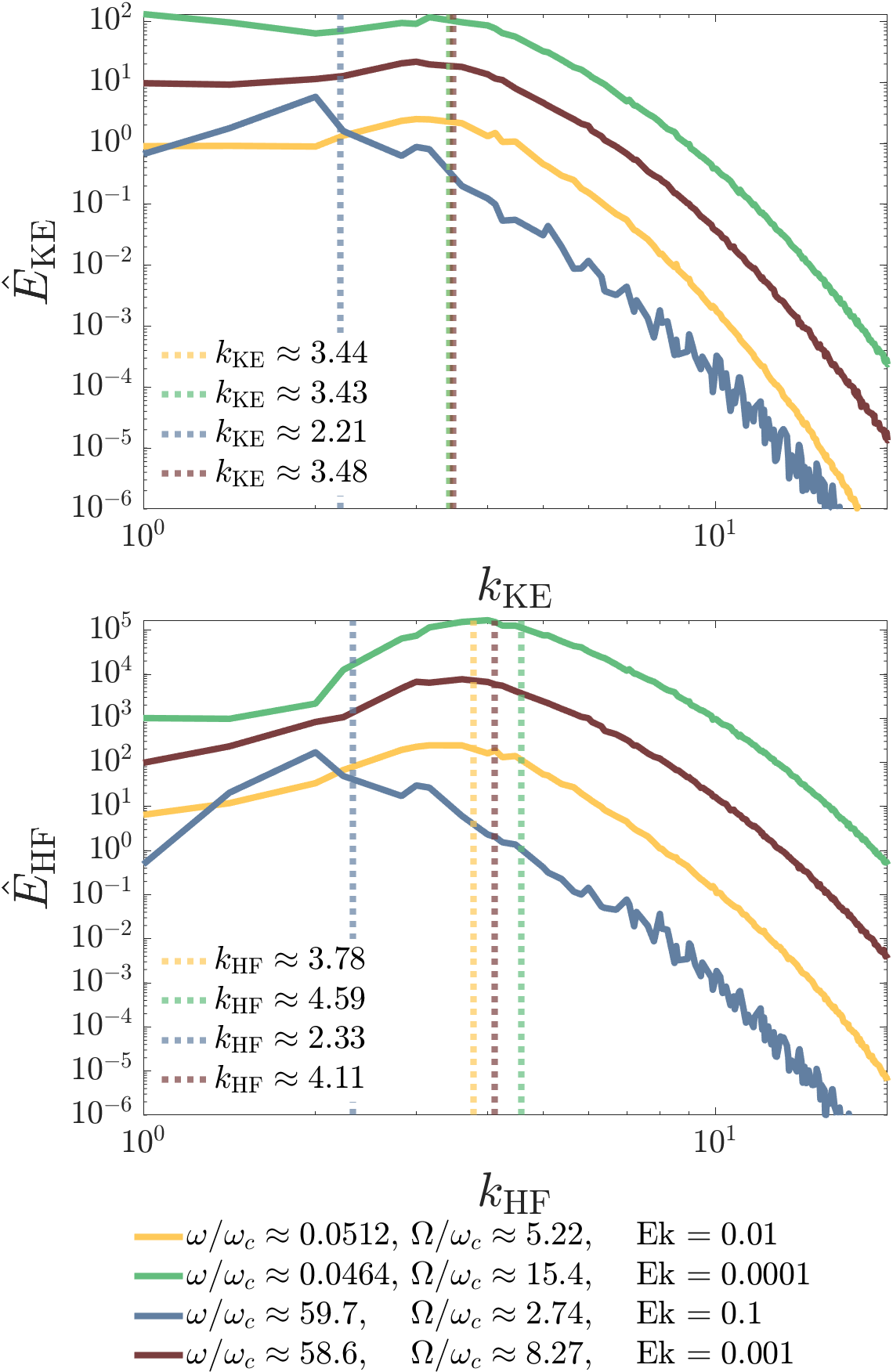}
	\caption{One dimensional kinetic energy (top) and heat flux (bottom) spectra for the cases shown in Fig.~\ref{figure_flowplots}. The vertical dotted lines denote the first spectral moment of the energy spectrum and can be thought of as a measure of the dominant scale in the flow. The dominant wavenumber for each spectrum is displayed in the legend of each panel. We report the scaled rotational frequency $\Omega/\omega_c$ in the legend and report the associated Rossby numbers for the given Ekman numbers in Appendix~\ref{appendix_simulation_parameters}. 
	Note that the domain sizes for these cases are $L_x = L_y \in \{4, 1, 7, 2\}$ (yellow, green, blue, and brown respectively). }
	\label{figure_1D_spectra_examples}
\end{figure}

We can observe qualitative agreement with equations~\ref{maths_RMLT_lengthscale} and \ref{maths_RMLT_velocity} in our representative cases in Fig.~\ref{figure_flowplots}.
The horizontal length-scale can be seen to decrease and the velocities to increase as we decrease the Ekman number (increase rotation rate). While quantitative evaluation of the convective velocity is straightforward, computing the length-scale of convection is always tricky, and since fixing the supercriticality results in a shallow Ekman number dependence on the length-scale of the convection (shallower than it would have done if we had fixed $\mathrm{Ra}$, for example), our choice to fix the criticality hinders our ability to robustly compare with RMLT.
Beyond the desire for a quantitative comparison between our simulations and RMLT, which we will return to shortly, in \citetalias{duguid_convective_2020} it was demonstrated that in the low-/intermediate frequency regimes the effective viscosity converges to become independent of the domain size when the dominant convective length-scales are properly resolved.
While in our previous work the kinetic energy spectrum was used to interpret whether or not the convection was adequately represented in our domain, rapidly rotating convection in periodic Cartesian boxes tends to form large-scale vortices on the domain size, which then dominate the energy spectrum for small wavenumbers \citep{guervilly_large_scale_2014,favier_inverse_2014,rubio_upscale_2014,guervilly_jets_2017,CurrieTobias2020}.
One way to determine a dominant length scale for the convection is to instead use the heat flux spectrum \citep[e.g.][]{barker_theory_2014,currie_convection_2020,devries_tidal_2023}.
We compute the kinetic energy and heat flux spectrum using a similar methodology as we explained in detail in \citetalias{duguid_convective_2020}. We first (spatially) Fourier transform the relevant velocity components and temperature perturbation as a function of the horizontal wavemodes $k_x$ and $k_y$, where we will denote horizontally Fourier transformed quantities as $\hat{\bullet}$.
Unlike in \citetalias{duguid_convective_2020}, we do not perform binning into integer rings
and instead plot each unique perpendicular wavemode $k_\perp = \sqrt{k_x^2 + k_y^2}$, which results in better resolved 1D spectra at the largest scales (smallest $k_\perp$).
We can compute a dominant length-scale by evaluating an expression for the first spectral moment\footnote{The first spectral moment can be thought of as a centre-of-mass of the spectrum.} using
\begin{align}
	k_\bullet ={}& \frac{ \int k_\perp \, \hat{E}_\bullet(k_\perp) \, \text{d} k_\perp   }{\int \hat{E}_\bullet(k_\perp) \, \text{d} k_\perp },
\end{align}
where $k_\bullet$ is the dominant wavemode according to this metric  
and $\hat{E}_\bullet$ is the spectral energy density of either the kinetic energy (KE) or heat flux (HF).
The spectral energy density for the kinetic energy can be defined as 
\begin{align}
	\hat{E}_\mathrm{KE} = {}& \frac{1}{4} \Big(\hat{u}_x\hat{u}_x^\ast + \hat{u}_y\hat{u}_y^\ast + \hat{u}_z\hat{u}_z^\ast  \Big),
\end{align}
while for the heat flux it is
\begin{align}
	\hat{E}_\mathrm{HF} = {}& \frac{1}{2} \Big(\hat{u}_z\hat{\theta}^\ast + \hat{u}_z^\ast\hat{\theta}  \Big) = \Re\left[ \hat{u}_z\hat{\theta}^\ast \right],
\end{align}
with $\hat{\bullet}^\ast$ denoting complex conjugates.
The dominant convective length-scale can be computed from the dominant wavemode, using
\begin{align}\label{maths_lengthscale}
\lambda_\bullet = \frac{L_x}{k_\bullet}\,.
\end{align}

In Fig.~\ref{figure_1D_spectra_examples} we show the spectra of kinetic energy and heat flux for our representative cases.
The peaks of the spectra are well resolved for both the kinetic energy and heat flux in all cases.
The dominant scales, as computed by the first spectral moment, are also displayed in the legends, where it can be seen that smaller Ekman numbers result in larger $k_\bullet$. This is consistent with the previous discussion on the effects of rotation on the length-scale of the convective modes.
It can be clearly seen that the dominant mode is well separated from the smallest wavenumber mode that can fit into the box, highlighting that the convection is resolved at large scales.
Furthermore, the evaluated length scale from the kinetic energy is in reasonable agreement with that evaluated from the heat flux, which is a good sign that the energetically dominant modes are adequately resolved and that no large-scale vortices are significantly contributing to our length-scale measure.
Given these results, this gives us confidence that any shear frequency dependence of the effective viscosity in the low-/intermediate regime is not due to the domain being artificially constrained.
As a further test of our domain size, we have performed a box size dependence study, which is reported in Appendix~\ref{appendix_domain_size}.
The main result presented there is that we find that our choices of domain size are indeed adequate for convergence of the quantities we are interested in (particularly the effective viscosity).

\begin{figure}
	\includegraphics[width=0.99\columnwidth]{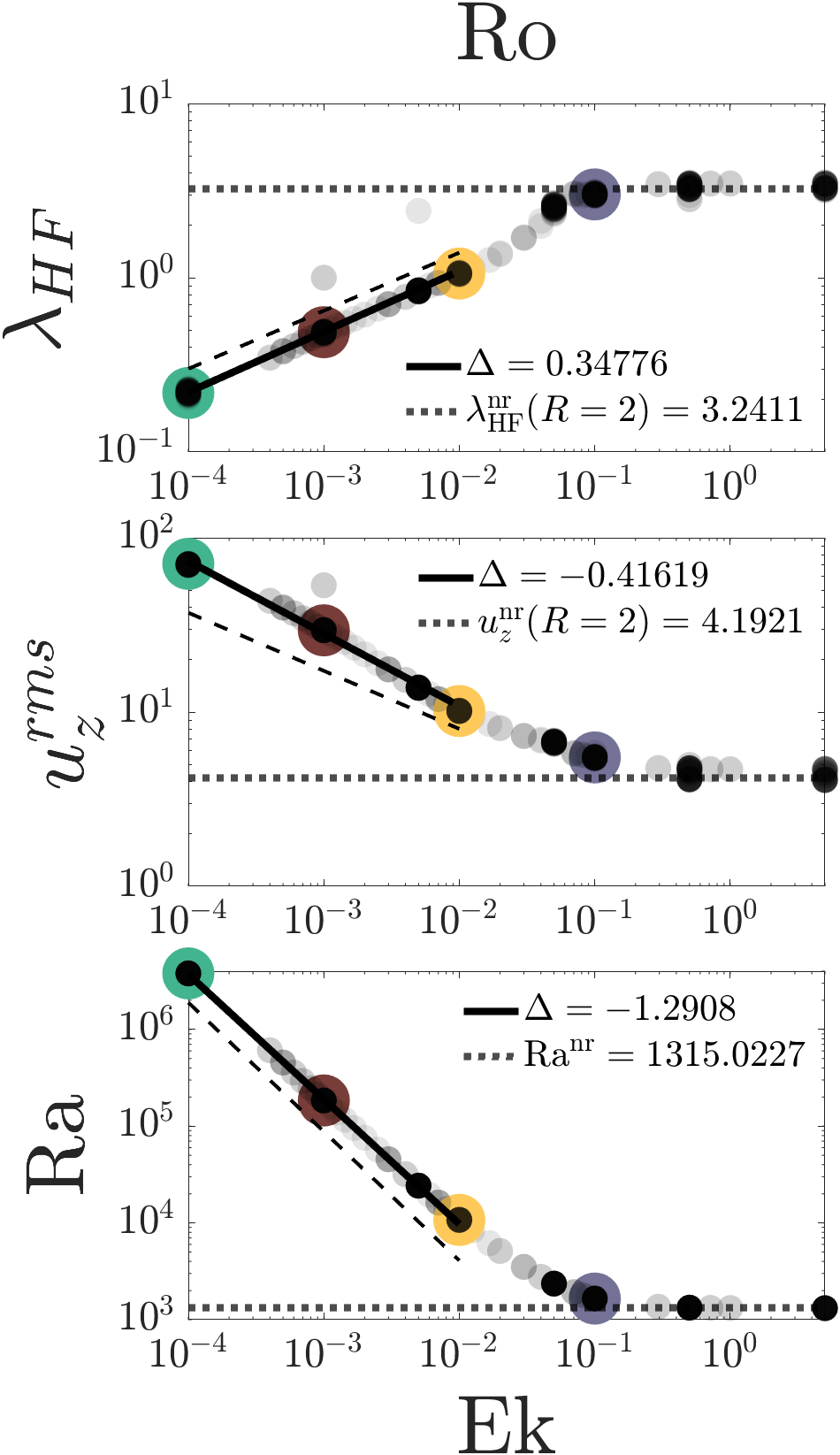}
	\caption{Heat flux length-scale (top), the time average of the root mean square  vertical velocity (middle), and Rayleigh number (bottom) each as a function of the Ekman number (bottom $x$-axis) and Rossby number (top $x$-axis). The solid lines denote a power law fit to the data within the domain of the fit line with the power law reported in the legend. The theoretical predictions (equations~\ref{maths_RMLT_lengthscale}, \ref{maths_RMLT_velocity}, and \ref{maths_Ra_Ek_scaling} respectively) from RMLT are plotted as dashed guidelines for comparison with our simulations. Horizontal dotted lines represent the average values of each quantity in the non-rotating cases. Coloured symbols indicate the representative cases presented in Fig.~\ref{figure_flowplots}, while all other symbols are transparent grey (hence black symbols consist of numerous simulations). Associated Rossby numbers are reported in Appendix~\ref{appendix_simulation_parameters}.}
	\label{figure_uzrms_lengthscale_scaling}
\end{figure}

For completeness, we note that the spectra in Fig.~\ref{figure_1D_spectra_examples} are zoomed in to highlight the small $k_\perp$ portion of the spectra and no features have been seen at the largest $k_\perp$, suggesting that the simulations are also well resolved at the smallest scales simulated.
Furthermore, it is worth highlighting that the kinetic energy spectra do not follow a Kolmogorov -5/3 power law, highlighting that despite the convection being chaotic, it is not turbulent in a Kolmogorovian sense \citep[as was assumed by][]{goldreich_turbulent_1977}.
Nevertheless, it was demonstrated in \citetalias{duguid_tidal_2020,duguid_convective_2020} that the transition from laminar to turbulent flows does not alter the shear frequency dependence of the effective viscosity, so we can be confident in our approach in simulating modest $R$.

In Fig.~\ref{figure_uzrms_lengthscale_scaling} we plot the heat flux length-scale $\lambda_\text{HF}$ (equation~\ref{maths_lengthscale}), the root mean square (rms) vertical velocity, and the Rayleigh number $\mathrm{Ra}$ (such that $\mathrm{R}=2$) each as a function of the Ekman number. 
It is clear that we can split the results into (at least) two regimes. 
A slowly rotating regime exists with $\mathrm{Ek} \gtrsim 10^{-1}$ that is characterised by an Ekman number-independence of the convective length-scale, rms vertical velocity, and Rayleigh number, which is in good agreement with the non-rotating results from our previous non-rotating simulations (shown in the dotted black line).
There is also a moderately rotating regime with $\mathrm{Ek} \lesssim 10^{-2}$, which is characterised by the power laws $\lambda_\text{HF} {\sim} \mathrm{Ek}^{0.34}$, $u_z^\mathrm{rms} {\sim} \mathrm{Ek}^{-0.43}$, and $\mathrm{Ra} {\sim} \mathrm{Ek}^{-1.29}$ each for $\mathrm{Ek} \lesssim 10^{-2}$.
The length-scale scaling is in good agreement with RMLT (equation~\ref{maths_RMLT_lengthscale}) which predicts a $1/3$ power law. 
Similarly, the scaling of $\mathrm{Ra}$ is in good agreement with equation~\ref{maths_Ra_Ek_scaling}, which predicts a $-4/3$ power law in the Ekman number.
For the velocity scaling, we have good qualitative agreement, but the scaling with Ekman number is stronger in our simulations than the predicted $-1/3$ from RMLT (equation~\ref{maths_RMLT_velocity}).
One explanation of this is that the vertical velocity is not being suppressed by rotation in our simulations as strongly as it would be in the RMLT regime.
The reason for this discrepancy is likely to be because, although we have a small Ekman number, the smallest convective Rossby number for our simulations (see Appendix~\ref{appendix_simulation_parameters} where we report the associated Rossby numbers) is $\mathrm{Ro}\approx 0.2$, which is not asymptotically small. 
Indeed, in \cite{barker_theory_2014}, their results suggest that Rossby numbers less than 0.1 are required for the convection to be sufficiently influenced by rotation to obtain the diffusion-free RMLT scaling. 
However, it is worth highlighting that in \cite{barker_theory_2014} (in particular their figure 4) there are suggestions that the length-scale (as reported by the wavemode in their figure) converges to the RMLT prediction at smaller rotation rates than the vertical velocity does, which is consistent with our present results.
It is important to highlight that reaching the RMLT regime for all quantities here would require simulating more extreme parameters, particularly larger Rayleigh numbers, resulting in higher Reynolds numbers and increased computational expense.
Since obtaining robust statistics of the interaction between the shear flow and the convection requires simulation times spanning multiple shear periods, an extensive parameter sweep in the diffusion-free RMLT regime would be very computationally expensive, particularly in the low-/intermediate frequency regimes where thousands of diffusion times can be required. In our previous work (\citetalias{duguid_tidal_2020,duguid_convective_2020}) we did not observe any quantitative change (in the re-scaled)
effective viscosity arising from the interaction between the shear flow and the convection as we increased the Rayleigh number\footnote{It was observed that increasing $\mathrm{Ra}$ pushed negative values of the effective viscosity to larger $\omega/\omega_c$.}. 
As such, these results, while not quite in the limit where we expect the RMLT regime to quantitatively apply, are unlikely to change substantially if they were, although future studies to confirm this in more rapidly rotating regimes, and with larger $R$, are warranted.
Regardless, it is clear that rotation is substantially influencing the convection in many of our simulations.

\section{Rotational dependence of the effective viscosity}\label{section_rotational_dependence}

We now turn our attention to exploring the resulting effective viscosity that arises from the interaction between the tidal-like shear flow and the convection. We have already described how the properties of convection are influenced by rotation in \S~\ref{section_flow}.
However, we would also like to determine whether the introduction of rotation changes the interaction between the tidal flow and convection beyond what we would expect from the rotational modification of the convection.

\begin{figure*}
	\includegraphics[width=2\columnwidth]{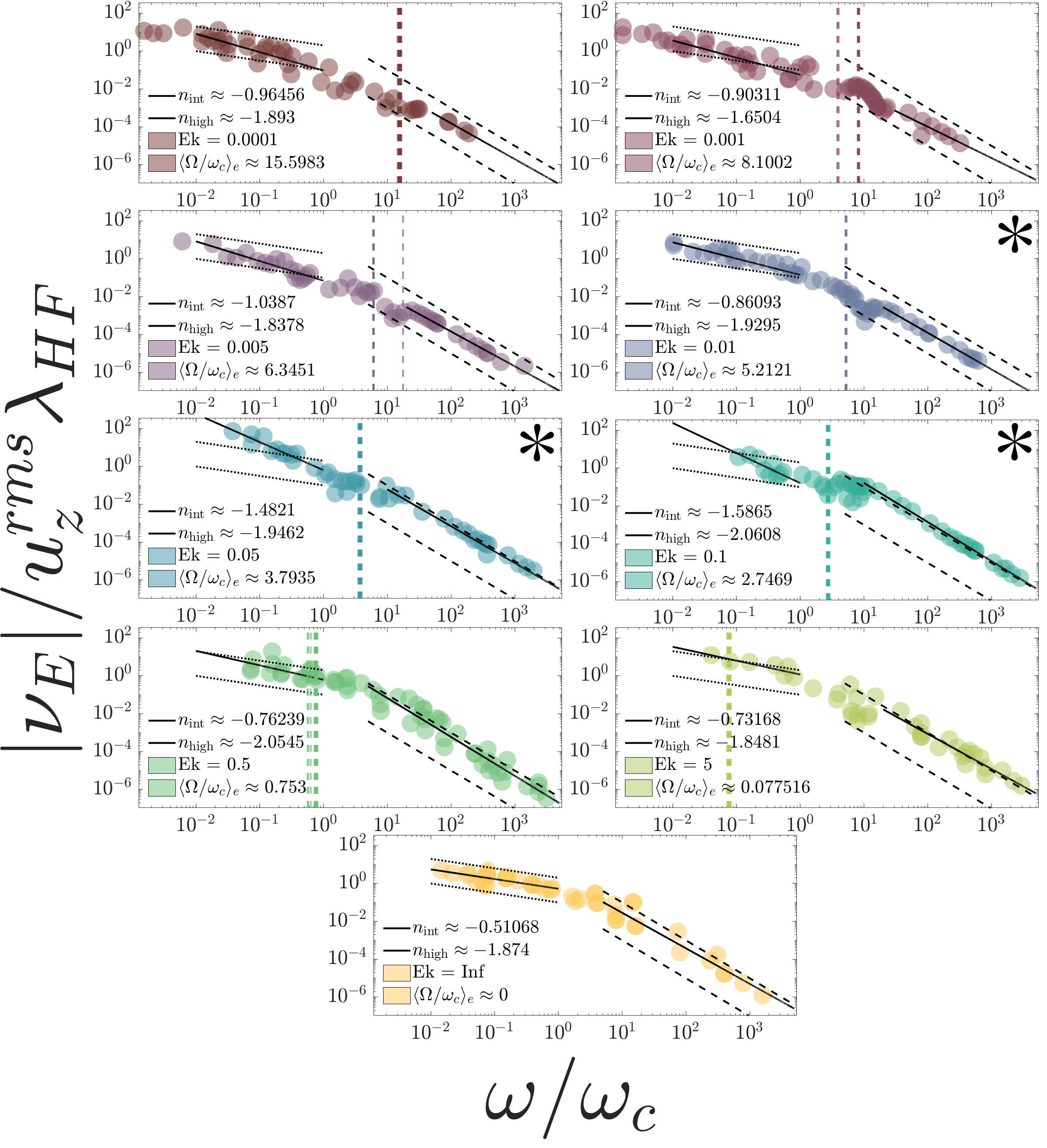}
	\caption{Plots of the scaled effective viscosity $\nu_E/(u_z^{\mathrm{rms}} \lambda_\mathrm{HF})$ as a function of the scaled tidal frequency $\omega/\omega_c$ (where $\omega_c$ is computed as in equation~\ref{maths_convective_frequency_velocity}) for each individual Ekman number. Note that $\mathrm{Ek} = \infty$ means that these simulations are non-rotating and involve data from our previous work (which include domain-constrained cases in the intermediate frequency regime). Vertical coloured lines denote the scaled rotation frequency $\Omega/\omega_c$ for each simulation with the ensemble average $\langle \Omega/\omega_c \rangle_e$ reported in the legend.
    We include two fit lines, as denoted by the legend, spanning low- and high-frequency regimes, respectively. We report the power law fits to the effective viscosity in the intermediate and high frequency regimes in the legend for each plot. The thin dotted and dashed lines are -0.5 and -2 power laws that we provide for reference. Plots highlighted by $\ast$ are the sets of simulations that fall within the transition region of rotating regimes observed in Fig.~\ref{figure_uzrms_lengthscale_scaling}.}
	\label{figure_omega_dependence}
\end{figure*}

If we adopt (non-rotating) mixing-length theory expectations for the effective viscosity, in the non-rotating case we can interpret our results using
\begin{align}\label{maths_MLT_nonrotating_nuE}
	\nu_E \sim u_\mathrm{mlt} l_\mathrm{mlt} \min\left(1, \left(\frac{\omega}{\omega_c}\right)^{n}   \right),
\end{align}
where $n$ gives the shear frequency dependence of the effective viscosity.
In \citetalias{duguid_convective_2020} it was found empirically that 
\begin{align}\label{maths_nuE_duguid}
	\nu_E \sim u_\mathrm{mlt} l_\mathrm{mlt} 
\begin{cases}
	5\,, & \dfrac{\omega}{\omega_c} \lesssim 10^{-2}\,, \\
	 \dfrac{1}{2} \left( \dfrac{\omega}{\omega_c} \right)^{-0.5}\,, & 10^{-2} \lesssim \dfrac{\omega}{\omega_c} \lesssim 5\,, \\
	 \dfrac{25}{\sqrt20} \left( \dfrac{\omega}{\omega_c} \right)^{-2}\,, &  \dfrac{\omega}{\omega_c} \gtrsim 5\,.
\end{cases}
\end{align}
Thus, $n\in\{0,-1/2,-2\}$ for the low, intermediate, and high frequency regimes, respectively. 
Similar results have been observed in \cite{vidal_turbulent_2020,vidal_efficiency_2020}, but they instead found $n\approx -1$ in the intermediate regime\footnote{This disagreement may stem from the greater computational cost of the spherical-domain simulations in \cite{vidal_turbulent_2020,vidal_efficiency_2020}, which limited their ability to probe the intermediate regime. As a result, their simulations may instead sample the transition between regimes. Alternatively, the discrepancy may reflect inherent differences between the local and global models.}.
In these expressions $u_\mathrm{mlt}$ is the characteristic convective velocity, $l_\mathrm{mlt}$ is the associated length-scale of the convection (typically assumed to be some measure for the `dominant' scale, which in the non-rotating case is taken as $d=1$), and $\omega_c$ is the convective frequency (of the energetically-dominant eddies), which is related to the convective velocity (through equation~\ref{maths_convective_frequency_velocity}).
From RMLT, it is known that the convective velocity (and hence convective frequency), as well as the dominant length-scale of the convection, depend on the rotation rate, as we highlighted in \S~\ref{section_flow}.
In \cite{devries_tidal_2023} the authors built on the empirical scaling of the effective viscosity in \citetalias{duguid_convective_2020} to include the influence of rotation on the convection \citep[see also][]{mathis_impact_2016}. 
They derive an RMLT-based expression for the effective viscosity by replacing $u_{\rm mlt}$ and $l_{\rm mlt}$ in equation~\ref{maths_nuE_duguid}
with the RMLT predictions (equations~\ref{maths_RMLT_lengthscale} and~\ref{maths_RMLT_velocity}), which in turn sets the convective frequency. Expressed in terms of the input parameters $R$ and $\mathrm{Ek}$, this gives 
\begin{align}
	\nu_E \sim 
\begin{cases}
	R^{3/2} \mathrm{Ek}^0\,, & \text{low frequency} \\
	R^{7/4} \mathrm{Ek}^{-1/3} \omega^{-1/2}\,, & \text{intermediate frequency} \\
	R^{5/2} \mathrm{Ek}^{-4/3} \omega^{-2}\,, & \text{high frequency} 
\end{cases}\,.
\end{align}
In the work of \cite{devries_tidal_2023}, the validity of adopting RMLT into the effective viscosity formalism was examined and determined to work well when compared with simulations. 
However, while their approach accounts for the influence of rotation on the convection, it does not account for any potential rotational dependence on the interaction between the tidal and convective flows in addition. In particular, while they probed into the intermediate regime, the range of scaled shear frequencies $\omega/\omega_c$ was still close to the transition region.
Therefore, we explore here whether there could be some rotational dependence of the effective viscosity arising from the interaction between the tidal-like shear flow and the convection.

\subsection{Evaluation of the effective viscosity}

With the above considerations, we will evaluate the effective viscosity describing the interaction between the tidal-like shear flow and the underlying rotating convection. The interaction results in energy transfer between the shear flow and the convection through a Reynolds stress. In principle, this energy transfer can be in either direction, as observed in \citetalias{duguid_tidal_2020,duguid_convective_2020}.
This energy transfer can be quantified in terms of an effective (eddy) viscosity, which we compute as (\citealt{ogilvie_interaction_2012,braviner_stellar_2015}; \citetalias{duguid_tidal_2020,duguid_convective_2020})
\begin{align}\label{maths_effective_viscosity}
	\nu_E(\omega) = \frac{-2}{a_0 \omega(T-T_0)} \int^T_{T_0} R_{xy}(t) \cos(\omega t) \, \text{d}t\,,
\end{align}
where the integration is taken over a suitable number of tidal periods. 
In practice, this means that we ensure that at least 5 complete tidal periods are averaged over, however, this limited number is only for the most computationally challenging simulations, which are those with the lowest shear frequency. Typically, and particularly within the high frequency regime, our simulations span hundreds to tens of thousands of tidal periods, with more tidal periods covered for higher shear frequencies.
We ensure convergence of the effective viscosity by checking that the sign of this quantity at $\pm 2$ standard deviations from the mean is the same as the sign of the computed value.
The Reynolds stress $R_{xy}(t)$ is defined in a volume averaged sense by
\begin{align}\label{maths_reynolds_stress}
	R_{xy}(t) = \frac{1}{V} \int_V u_x u_y \, \text{d}V \,.
\end{align} 
Where $\nu_E(\omega)$ is positive (negative), this represents energy being transferred from the shear flow (convection) into the convection (shear flow). Note that $\nu_E$ is simply a way to interpret the net energy transfer rate from the tidal flow into the convection (or vice versa), which we directly measure in simulations. In computing this quantity, we do not invoke any crude eddy viscosity model.

\subsection{Effective viscosity: frequency scaling dependence on rotation} \label{section_rotation_dependence}

We reconsider equation~\ref{maths_MLT_nonrotating_nuE} and ask where rotation might appear, beyond where it pertains to the convective velocity, length-scale and frequency. 
One way in which the effects of rotation could additionally appear in modifications to equation~\ref{maths_MLT_nonrotating_nuE} is in the exponent $n$, describing the shear frequency dependence. 
Given that this exponent has already been demonstrated to depend on the ratio of two timescales (through the frequency ratio $\omega/\omega_c$), it is reasonable to hypothesize that the exponent could also depend on the ratio of rotational and convective frequencies $\Omega/\omega_c$.
As such, in this section we explore the ansatz 
\begin{align}\label{maths_nuE_n}
	\nu_E \sim 
\begin{cases}
	R^{3/2} \mathrm{Ek}^0\,, & \text{low frequency} \\
	R^{7/4} \mathrm{Ek}^{-1/3} \omega^{n(\Omega/\omega_c)}\,, & \text{intermediate frequency} \\
	R^{5/2} \mathrm{Ek}^{-4/3} \omega^{n(\Omega/\omega_c)}\,, & \text{high frequency} 
\end{cases}\,,
\end{align}
which in terms of eq.~\ref{maths_MLT_nonrotating_nuE} (that is, representing it without using non-dimensional numbers) can be written as 
\begin{align}\label{maths_MLT_rotating_nuE_proposed_n}
	\nu_E \sim u_\mathrm{rmlt} l_\mathrm{rmlt} \min\left(1, \left(\frac{\omega}{\omega_c}\right)^{n(\Omega/\omega_c)}   \right)  \,.
\end{align}
The rotational dependence has been carefully introduced so that it doesn't break the diffusion-free nature of the expression for the effective viscosity found in e.g.~\citetalias{duguid_convective_2020}.
As such, our introduction of a potential rotational dependence of $n$ retains the interpretation of the effective viscosity as a local measure, which can in principle be integrated throughout a convective layer to determine the total dissipation \citep[e.g.][]{barker_tidal_2020}.
We note that if rotation does not affect this power law, then we would expect to recover $n=\{0,-1/2,-2\}$ in the three regimes described previously for all values of $\Omega$.

The other terms in equation~\ref{maths_MLT_rotating_nuE_proposed_n} are all related to the convection itself and will depend on rotation.
As such, we will scale the effective viscosity in our calculations by $u_z^\mathrm{rms} \lambda_\mathrm{HF}$ (defined in \S~\ref{section_flow}) to enable comparison across different rotation rates.
We will also use the horizontal heat flux length-scale to determine $\omega_c$ as defined by equation~\ref{maths_convective_frequency_velocity}.
This approach is the same as that of \citetalias{duguid_tidal_2020,duguid_convective_2020} but we replace the length-scale $d$ by the more relevant (for rotating convection) heat flux length-scale $\lambda_\mathrm{HF}$.

In Fig.~\ref{figure_omega_dependence} we plot the scaled effective viscosity $\nu_E/(u_z^{rms}\lambda_\mathrm{HF})$ as a function of the scaled shear frequency $\omega/\omega_c$ for each Ekman number (which is directly related to the rotation rate $\Omega$, as explained in \S~\ref{section_parameter_survey}), also including non-rotating cases for comparison.
The scaled rotation frequency ($\Omega/\omega_c$) is plotted for each case as dashed vertical lines.
For each Ekman number, the scaled rotation rate is, to a good approximation, constant, varying only due to slight fluctuations in the convective velocity between the different cases in each panel.
As such, we define an ensemble-averaged scaled rotation rate $\langle \Omega/\omega_c\rangle_e$ that closely approximates the true scaled rotation rate of any simulation with a given Ekman number. We report $\langle \Omega/\omega_c\rangle_e$ in Fig.~\ref{figure_omega_dependence} for each rotation rate.
Fig.~\ref{figure_uzrms_lengthscale_scaling} also shows that the transition between a slowly (or non-) rotating regime and a moderately rotating regime occurs somewhere in $\mathrm{Ek} \in (10^{-2}, 10^{-1})$. The sets of simulations that lie within the transition region are highlighted in Fig.~\ref{figure_omega_dependence} by an $\ast$.
This corresponds to a range in the ensemble-averaged rotation frequency of $\langle \Omega/\omega_c\rangle_e \approx (2.75, 5.2)$, where values above these can be considered to be moderately rotating, while lower values can be considered slowly (or non-) rotating.
For comparison with \citetalias{duguid_tidal_2020,duguid_convective_2020}, we plot guidelines for a -2 power law in the high frequency regime and a $-0.5$ power law in the intermediate regime.

In all cases, for sufficiently large scaled shear frequencies, we observe a distinct high frequency regime. 
We obtain a power law of approximately $-2$ for all $\mathrm{Ek}$, which is in excellent agreement with previous work (with and without rotation).
When the scaled rotational frequency coincides with the high frequency regime (i.e., when $\Omega/\omega_c \gtrsim 5$) we observe resonant effects which manifest as localised, in scaled shear frequency space, reductions in the effective viscosity at twice the scaled rotational frequency which corresponds to the upper limit of the inertial frequency range $\omega = 2\Omega$.
This is clearest in the cases $\mathrm{Ek} = 0.001$ and $0.01$, where we observe a localised reduction in the effective viscosity at $\omega/\omega_c \approx 16$ and $10$, respectively (at which $\Omega/\omega_c \approx 8.1$ and $5.2$).
In all previous work the transition between the high and intermediate frequency regimes occured at $\omega/\omega_c \approx 5$.
This transition is not significantly modified when  $\Omega/\omega_c \lesssim 5$.
However, it is unclear whether (or not) the transition moves to higher scaled frequencies when $\Omega/\omega_c \gtrsim 5$. While this is suggested by the $\mathrm{Ek} = 0.0001$ case, this is probably explained by an obfuscation of the transition between regimes due to the aforementioned resonant effects.

The intermediate frequency regimes can be defined in all cases with $10^{-2} \lesssim \omega/\omega_c \lesssim 1$ where the lower limit is assumed to hold from the non-rotating cases we explored previously.
Unlike the high frequency regime we observe some variation in frequency dependence within this regime. 
Such variation is not unexpected, as there is some disagreement in the literature as to what exactly the power law in this regime should be.
Indeed, \cite{vidal_turbulent_2020} observed a -1 trend while \citetalias{duguid_convective_2020} observed closer to -0.5.
Unlike in the high frequency regime, we do not observe any localised resonant effects when the rotational frequency lies within the intermediate regime ($10^{-2} \lesssim\Omega/\omega_c \lesssim 1$).

The low frequency regime that is characterised by a frequency-independent effective viscosity is not clearly observed for any Ekman number explored in this work although hints of it may exist for the lowest two Ekman numbers. 
While in \citetalias{duguid_tidal_2020} the low frequency regime was observed for $R\gtrsim 50$ at $\omega/\omega_c \approx 10^{-2}$, the low frequency regime was not clearly reported for $R=2$ cases with sufficiently large domains to recover the intermediate regime.
This is largely due to the computational challenge required to simulate many oscillation periods of the shear flow at such low frequencies, which requires thousands of thermal diffusion times (whereas most studies of convection in the literature have been run for fewer than 10 diffusion times). 
It is expected that a frequency independent regime must exist for sufficiently small $\omega/\omega_c$; what is unclear is if increasing the rotation rate might change the boundary between the intermediate and low frequency regimes.
However, given the tenuous signs of a transition into the low frequency regime for our lowest Ekman number cases at $\omega/\omega_c \approx 10^{-2}$, there is some evidence that rotation does not strongly influence the transition frequency.

Despite the introduction of a new frequency into the system, we observed no clear evidence of any additional regimes for a given Ekman number. 
This does not rule out the existence of an additional regime when $\Omega/\omega_c \gg \omega/\omega_c$ that might exist between these two scaled rotational frequencies that may be observable with even higher rotation rates.

For each Ekman number, we perform a linear regression of the logarithm of the data for each regime to evaluate the power law exponent.  For the high frequency regime, we use data in the range of frequencies $\omega/\omega_c > 5$ when $\langle \Omega/\omega_c\rangle_e<5$ in line with the non-rotating simulations (\citetalias{duguid_tidal_2020,duguid_convective_2020}).
When $\langle \Omega/\omega_c\rangle_e>5$ we choose by eye a lower limit, such that our results are not adversely affected by the aforementioned resonant effects or the potential existence of a new regime as described above.
In the intermediate regime, we do not need to limit the frequency range to as resonant effects are absent, and so use the frequency range $10^{-2} \lesssim \omega/\omega_c \lesssim 1$. Best fit lines spanning the frequencies used to evaluate the associated power laws can be seen in Fig.~\ref{figure_omega_dependence}. 
The numerical values of the power law exponent in the high ($n_\text{high}$) and intermediate ($n_\text{int}$) frequency regimes are reported in the legend.

\begin{figure}
	\includegraphics[width=0.75\columnwidth]{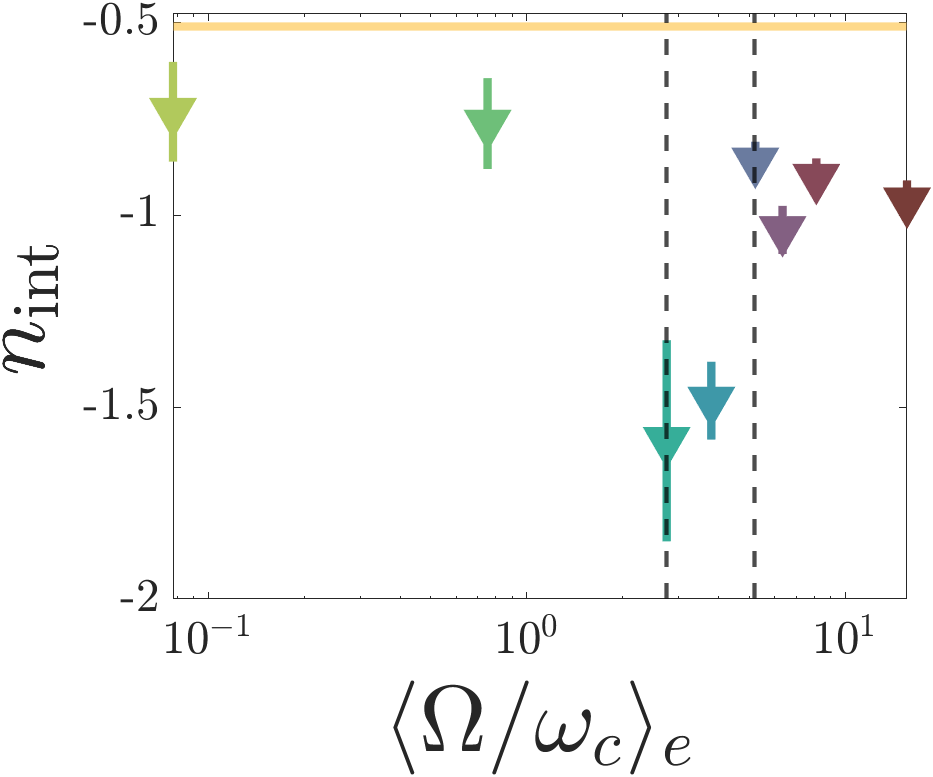}
	\includegraphics[width=0.75\columnwidth]{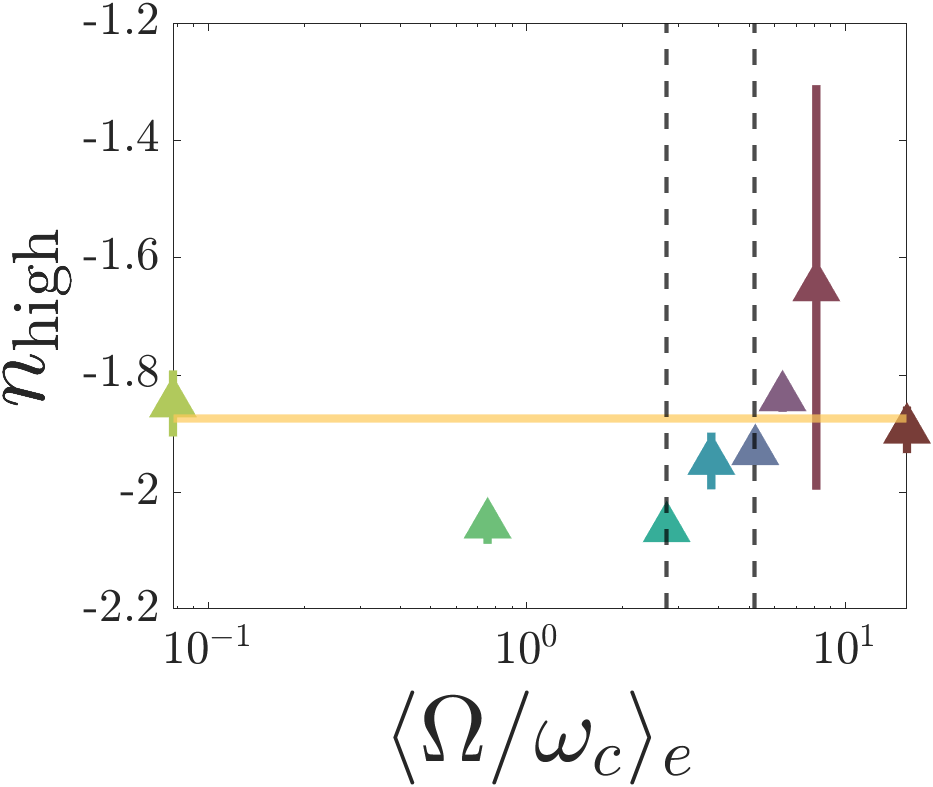}
	\caption{Plots of the power law exponent in the intermediate (top) and high (bottom) frequency regimes as a function of the ensemble-averaged scaled rotation frequency $\langle \Omega/\omega_c\rangle_e$. The solid yellow lines denotes the non-rotating cases ($\mathrm{Ek}=\infty$). Vertical lines highlight the transition region between the slowly (non-) rotating regime and the moderately rotating regime as observed in Fig.~\ref{figure_uzrms_lengthscale_scaling}. The plot colours match those of Fig.~\ref{figure_omega_dependence} for comparison.}
	\label{figure_nuE_singles_gradients}
\end{figure}

To explore the variation in the power law of the frequency dependence, we plot the power law for the high ($n_\text{high}$) and intermediate ($n_\text{int}$) frequency regimes as a function of $\langle \Omega/\omega_c\rangle_e$ in Fig.~\ref{figure_nuE_singles_gradients}, with the non-rotating power law displayed as the horizontal lines for comparison. 
Error bars are included to show 95\% confidence intervals, calculated using the standard deviation of the value of the slope.

Fig.~\ref{figure_nuE_singles_gradients} highlights that in the high frequency regime the power law in the effective viscosity is in excellent agreement with previous works finding $n_\text{high} = -2$. This holds regardless of whether we are in the slowly (or non-) rotating or moderately rotating regimes, where the transition between these is denoted by the vertical dashed lines. Deviations can be explained by some localised scatter in the effective viscosity within this regime. This scatter is not surprising given the transient flows, particularly in the evaluation of the effective viscosity using a cumulative integral of a temporally-fluctuating quantity \citep{duguid_tidal_2020}.
As such, with the exception of when the scaled shear frequency is resonant with the scaled rotational frequency, rotation seems to have little impact on the high frequency regime's scaling exponent $n_\text{high}$.

For $n_\text{int}$ we see that, for most values of the scaled rotation rate, the power law falls in the range $n_\text{int} \approx (-0.6, -1)$.
Neglecting the two outliers, there is a tenuous trend from $n_\text{int} \approx -1$ for the highest rotation rates to $-0.6$ for the lowest rotation rates, which appear to be approaching the non-rotating result.
The outlying cases occur for $\langle \Omega/\omega_c\rangle_e \approx \{2.75, 3.8\}$ (which are the $\mathrm{Ek} \in \{0.1,0.05\}$ cases from Fig.~\ref{figure_omega_dependence}, respectively) where we find $n_\text{int} \approx \{-1.59, -1.48\}$, respectively.
For these two sets of simulations the scaled rotation rate occurs at approximately the empirically determined transition between the intermediate and high frequency regimes $\omega/\omega_c \approx 5$.
However, these two sets of simulations have rotation rates that sit in the transition between weakly (non-) rotating and moderately rotating regimes, as we have determined from Fig.~\ref{figure_uzrms_lengthscale_scaling}.
The implication being that when convection is resonant with the rotational frequency, the effective viscosity can be greatly enhanced for tidal shear frequencies within the low and intermediate regimes.
For example, when $\langle \Omega/\omega_c\rangle_e \approx  3.8$ (which is $\mathrm{Ek} = 0.05$), our lowest frequency simulations consistently result in $\nu_E/u_z^\text{rms}\lambda_\mathrm{HF} \approx 10^2$, which is significantly larger than in cases where rotation and convection are not resonant. 
This result suggests that inertial waves can be excited indirectly by the tidal forcing (rather than by linearly exciting these waves directly, which is impossible in our model).

For our most rapidly rotating cases, there is still a weak downward trend in $n_\text{int}$ as a function of $\Omega$, but we lack sufficient data to determine what $n_\text{int}$ converges to in the limit $\Omega \rightarrow \infty$. As such, it would be insightful to explore even more rapidly rotating cases in the future, however, such simulations would be computationally challenging.

In previous work (\citetalias{duguid_tidal_2020,duguid_convective_2020}) negative values of the effective viscosity were found at all shear frequencies for sufficiently low supercriticalities $R$ such that the convection excites only a small number of convective modes.
As $R$ was increased, the negative effective viscosities were pushed to increasingly higher $\omega/\omega_c$, as more convective modes were excited.
In our present rotating simulations we observe both positive and negative effective viscosities for all frequencies explored. 
In the rotating simulations, the domain size has been made large enough so as to not constrain the convection, and hence multiple convective modes exist within the domain, as demonstrated in the flow plots in Fig.~\ref{figure_flowplots} and the spectra in Fig.~\ref{figure_1D_spectra_examples}.
Despite having multiple convective modes in our rotating simulations, it is likely that due to the low supercriticality, we have not excited enough modes to push the net contribution from all of them to be positive. 
As such, the result of both signs of effective viscosity at all shear frequencies is consistent with the previous non-rotating work.
It would be interesting to determine whether these negative values persist in rotating simulations with larger $R$.

From this analysis, we have observed several effects of rotation on the effective viscosity, particularly its effects on the power law frequency exponents.
However, this is not the only way rotation could enter the expression for the effective viscosity.
Indeed, from Fig.~\ref{figure_omega_dependence} we can see that for the slower rotating cases in the high frequency regime, the data points lie on the upper $-2$ power law guideline, while for the more rapidly rotating cases the data points lie between the two guides. 
This observation hints at some additional rotational dependence of the effective viscosity beyond that captured by considering modifications to the convection itself and to the effective viscosity's dependence on frequency.

\subsection{Effective viscosity: rotational dependence of its magnitude}\label{section_magnitude_rotational_dependence}

Another possibility for rotation to modify the effective viscosity (equation~\ref{maths_MLT_nonrotating_nuE}) is through a more general rotational dependence of its magnitude (i.e.~the coefficient of $u_\mathrm{rmlt}l_\mathrm{rmlt}$).
There are hints of such a possible dependence on rotation in Fig.~\ref{figure_omega_dependence}.
For $\mathrm{Ek} = 0.001$ in the high frequency regime, the data lies between the guide lines, whereas for $\mathrm{Ek} = 0.1$ the data lies on the upper guideline.

\begin{figure}
	\includegraphics[width=1\columnwidth]{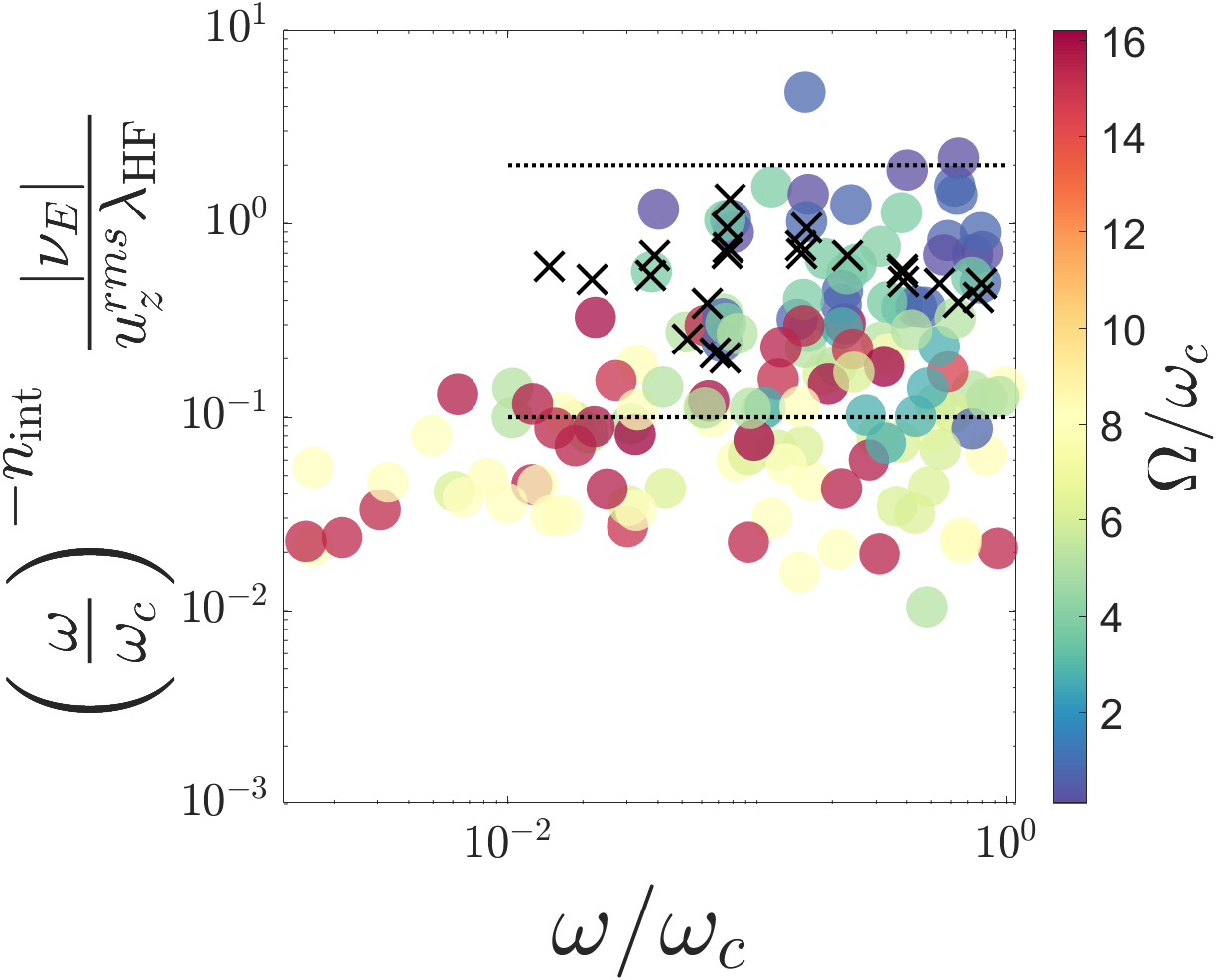}
	\includegraphics[width=1\columnwidth]{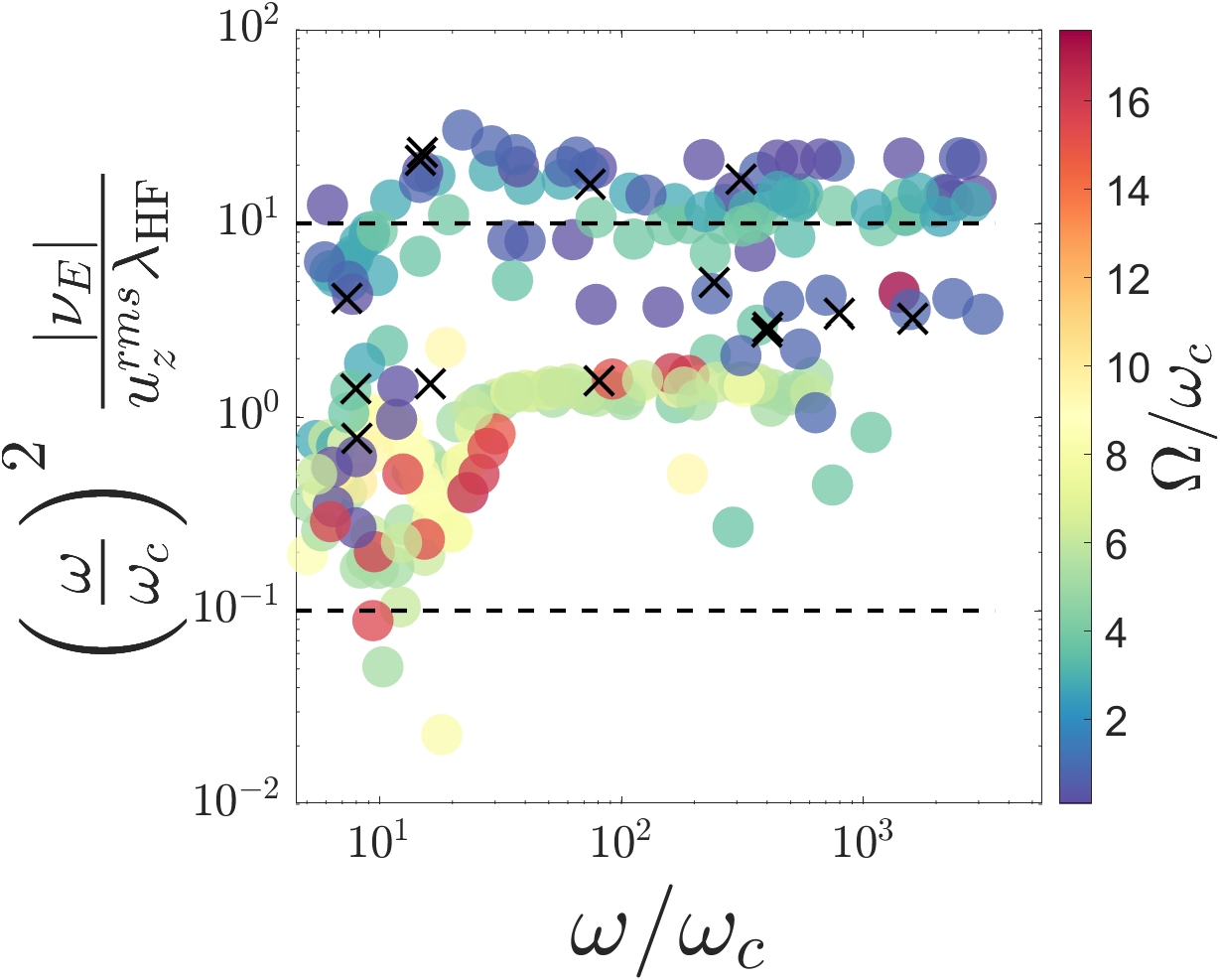}
	\caption{The scaled effective viscosity as a function of the scaled shear frequency for the low and intermediate frequency regimes (top), and the high frequency regime (bottom). In both figures the simulations are coloured by the scaled rotation rate. We approximately scale out the intermediate and high frequency dependence in each of the plots by scaling the effective viscosity by $(\omega/\omega_c)^{-n_\mathrm{int}}$, as determined from \S~\ref{section_rotation_dependence}, for the low/intermediate frequency regime cases, and $(\omega/\omega_c)^{2}$ for the high frequency regime. The horizontal guidelines span the intermediate or high frequency regimes. We include the non-rotating cases for reference as the black crosses.}
	\label{figure_rotation_dependence}
\end{figure}

We explore this more clearly in Fig.~\ref{figure_rotation_dependence}, where we separate the low/intermediate cases from those in the high frequency regime. 
We colour the data by the scaled rotation rate for comparison with Fig.~\ref{figure_omega_dependence} and include the non-rotating cases as crosses for reference.
To make any rotational dependence stand out, we also scale the effective viscosity in the low/intermediate frequency regime by $(\omega/\omega_c)^{-n_\mathrm{int}}$, taking $n_\mathrm{int}$ from our findings in \S~\ref{section_rotation_dependence}, and in the high frequency regime by $(\omega/\omega_c)^2$.
The guidelines are the same as those seen in Fig.~\ref{figure_omega_dependence} but scaled by the non-rotating power laws,  $(\omega/\omega_c)^{0.5}$ for the low/intermediate frequency regime and $(\omega/\omega_c)^2$ for the high frequency regime.

Firstly, we consider the low/intermediate frequency regime. 
There is a tenuous trend for more rapidly rotating cases to have smaller effective viscosities than slowly rotating cases.
The strongest evidence is provided by non-rotating cases, which consistently have larger effective viscosities than cases with $\Omega/\omega_c \approx 16$.
Unfortunately, it is not possible to determine an approximate expression for this dependence of the magnitude of $\nu_E$ because the natural variation in this quantity for a given set of parameters is comparable.
For example, the approximate difference between the effective viscosity in the most rapidly rotating cases and the non-rotating cases is 1-2 orders of magnitude, which is the same magnitude of the ensemble variation in the effective viscosity (the clearest example of the ensemble variation can be seen in the set of 4 cases with $\Omega/\omega_c \approx 16$, red symbols, with $\omega/\omega_c \approx 3\times10^{-2}$ where the effective viscosity varies by an order of magnitude). Nevertheless, these results hint that there may be an underlying rotational dependence on the interaction in this regime that warrants further attention.

As previously highlighted, the frequency dependence of the intermediate frequency regime is sensitive to the size of the domain, where the dominant convective mode must be adequately represented at the largest scales.
However, we have performed a domain size convergence study that is partially reported in Appendix.~\ref{appendix_domain_size}.
One of the results of this is that the slowly (or non-) rotating cases typically need significantly larger domain sizes to resolve the much larger convective length-scales associated with their weaker rotations. 
The consequence, as observed in \citetalias{duguid_convective_2020}, is that when the domain is insufficiently large, the frequency-dependence and magnitude of the effective viscosity is adversely affected. 
As such, if the slowly rotating cases were constrained by the domain size, we would expect the reported effective viscosities to be lower than seen in Fig.~\ref{figure_rotation_dependence}, which would cause a larger difference between slowly and moderately rotating cases.
Thus, it seems unlikely that the rotational dependence in the low/intermediate frequency regime is an artefact of the domain size.

The picture in the high frequency regime is much clearer, although it raises an interesting question.
With the high frequency regime we appear to have an imperfect partitioning between non-/slowly and rapid rotating cases, with a transition between them when $\Omega/\omega_c \approx 4$, and a separation between the two branches of around an order of magnitude.
This partitioning is certainly not strict, as is particularly evidenced by one of the non-rotating cases with $\omega/\omega_c \approx 10^2$ having a lower effective viscosity than the upper branch.
The observed partitioning apparently disagrees with the arguments of \cite{devries_tidal_2023} and \cite{fuller_excitation_2026}, whose RMLT-based predictions were that the rotating and non-rotating effective viscosities should be the same. 
However, their arguments apply only up to an order-unity factor that was implicitly assumed to be independent of rotation. Our results suggest that this factor may in fact depend on rotation.
This raises the question of what is causing this partitioning and if this is due to the relatively low supercriticality of the convection, where only a discrete set of convective modes exist within the domain.
Alternatively, it could be related to the transition to RMLT highlighted in Fig.~\ref{figure_uzrms_lengthscale_scaling}.
It would be informative to explore more turbulent cases to determine whether this partitioning persists.
A third possibility is that rotation modifies the interaction between the convection and the tidal flow directly, beyond its influence on the convection itself; in the following section, our complementary asymptotic analysis of the high frequency regime shows that this is indeed expected.
It would be informative to explore more turbulent cases to determine whether this partitioning persists.

To summarise, our exploration into the effects of rotation suggests that there may be a fundamental rotational dependence of the interaction between the tidal like shear flow and the convection, in addition to the dependence of the convective velocities and length-scales on rotation.
However, the nature of this dependence, as well as the physical mechanism behind it, remains unclear at present.

\section{Asymptotic linear analysis for high frequency tidal flows}\label{appendix_extension_of_ol2012}

To complement our numerical results described in the previous sections, we turn to performing an independent asymptotic analysis in the high frequency regime. 
We extend the linear asymptotic analysis of \cite{ogilvie_interaction_2012} for high-frequency oscillatory shear to account for the effects of rotation with the primary objective being to determine if rotation alters the frequency dependence of the effective viscosity.
The incorporation of buoyancy forces (\citetalias{duguid_tidal_2020}) into the linear asymptotic analysis (which was found to be necessary to explain our non-rotating results) appears only as an additive modification to the result of \cite{ogilvie_interaction_2012}.
It can be shown that the inclusion of rotation does not influence these additive terms from \citetalias{duguid_tidal_2020}, although for brevity we will not formally demonstrate this here.
As such, we will focus our attention on directly extending the analysis of \cite{ogilvie_interaction_2012}, highlighting where the buoyancy modifications would be introduced, and reintroducing the additive buoyancy terms at the end.

We work with dimensional equations and use the same notation as in \citet{ogilvie_interaction_2012,braviner_stellar_2015}; \citetalias{duguid_tidal_2020} for consistency. 
The rotation is assumed to be vertically aligned such that $\boldsymbol{\Omega} = \Omega \mathbf{e}_z$, as in the rest of the paper, which leads to the governing equations for a three dimensional incompressible fluid in a rotating frame, 
\begin{subequations}\label{maths_asymptotics_governing}
\begin{gather}
	(\partial_t + u_j \partial_j ) u_i = - \partial_i P + \nu\partial_j \partial_j u_i + \tilde{f}_i + 2\Omega (\delta_{1i} u_y - \delta_{2i} u_x)  \,,\\
	\partial_i u_i = 0  \,,
\end{gather}
\end{subequations}
written in standard three dimensional index notation and $\delta_{\bullet \bullet}$ is the Kronecker delta.
The forcing $\tilde{f}_i$ is the body force required to drive the fluid flow whose response to the shear we wish to measure. 
In principle, this could be any flow we wish (e.g. an ABC flow, as in \citealt{braviner_stellar_2015}) but in the current context this would be considered as the convection.
We define the sheared coordinate frame
\begin{equation}
	x' = x\,, \quad y'=y-x a(t) \,, \quad z' = z \,, \quad \text{and} \quad  t'=t,
\end{equation}
where $a(t)$ is our time-dependent (oscillatory) shear, which for now we keep general. Under the shearing co-ordinate transformation, partial derivatives become
\begin{gather}
	\dfrac{\partial}{\partial x} = \dfrac{\partial }{\partial x'} - a(t)\dfrac{\partial}{\partial y'} \,,\quad\quad \dfrac{\partial}{\partial y} = \dfrac{\partial}{\partial y'}\,, \nonumber \\
	\dfrac{\partial}{\partial z} = \dfrac{\partial}{\partial z'}\,,\quad\quad
	\dfrac{\partial}{\partial t} = \dfrac{\partial}{\partial t'} - \dot{a}(t) x \dfrac{\partial}{\partial y'}   \,. 
\end{gather}
We also define the velocity components
\begin{equation}
	u_x = v_x\,, \quad \quad u_y = v_y +\dot{a} x\,, \quad \quad u_z = v_z \,.
\end{equation}	
Applying the sheared coordinates to equations~\ref{maths_asymptotics_governing}, we then have
\begin{subequations}\label{maths_equations_in_sheared_coordinates}
\begin{gather}
	[\partial_t^{\prime} + v_j(\partial_j^{\prime}-a\delta_{j1}\partial_y^{\prime})]v_i + \dot{a} v_x \delta_{i2} =  -(\partial_i^{\prime} - a \delta_{i1} \partial_y^{\prime})P \nonumber \\
	 \quad\quad+ \nu(\partial_j^{\prime} - a \delta_{j1}\partial_y^{\prime})(\partial_j^{\prime} - a \delta_{j1}\partial_y^{\prime})v_i +f_i  \nonumber \\
	 \quad\quad - 2\Omega( \delta_{i2}v_x - \delta_{i1}v_y) \,,
 \\
	(\partial_i^{\prime}-a \delta_{i1} \partial_y^{\prime})v_i =  0 \,.
\end{gather}	
\end{subequations}
If we linearise these two equations in $a$ (i.e., we consider weak shear), we obtain
\begin{align}
	[\partial_t^{\prime} + v_j\partial_j^{\prime}]v_i  ={} & -\partial_i^{\prime} P + \nu\Delta^{\prime} v_i +f_i - 2\Omega ( \delta_{i2}v_x - \delta_{i1}v_y)\,, \\
	\partial_i^{\prime}v_i ={}& 0 \,.	
\end{align}
We now take the divergence of the linearised momentum equation and assume that the body forcing that maintains the shear is divergence free ($\partial_i^{\prime}f_i = 0$). This is strictly invalid for buoyancy forces and requires the modifications introduced in \citetalias{duguid_tidal_2020} to correctly describe them; however, this does not affect our analysis of the inclusion of rotation.
As such, we take the divergence free approach for simplicity of presentation here, with the understanding that when we later include the additive buoyancy terms from \citetalias{duguid_tidal_2020} we are explicitly relaxing this assumption.
Thus, we can, by using the linearised continuity equation, obtain an invertible Poisson equation for the pressure, of the form
\begin{align}
	\Delta^{\prime} P ={}& -(\partial_i^{\prime}v_j)(\partial_j^{\prime}v_i)  - 2\Omega \partial_i^{\prime}( \delta_{i2}v_x - \delta_{i1}v_y)\,, \label{maths_poisson_pressure}
\end{align}
where the linear operator $\Delta ^{\prime}$ is defined as
\begin{align}
	\Delta^{\prime}
	=& \Delta + 2 a \partial_x^{\prime} \partial_y^{\prime} - a^2 \partial_y^{\prime 2}\,.
\end{align}	
The introduction of rotation results in the above modification to the equation for the pressure found by \cite{ogilvie_interaction_2012}. However, unlike the extension to include thermal effects in \citetalias{duguid_tidal_2020}, where a modification to the pressure was the key difference, the inclusion of rotation also manifests itself in the appearance of Coriolis forces in the momentum equation, which then must be followed through carefully in the analysis below.

We continue from equation~\ref{maths_equations_in_sheared_coordinates} and linearise using
\begin{equation}
	v_i = \bar{v}_i + \delta v_i \,, \quad P=\bar{P}+\delta P\,,
\end{equation}	
noting that $\delta_{\bullet \bullet}$ is the Kronecker delta, while $\delta v_i$ (for example) denotes a perturbed quantity. 
We thus obtain
\begin{align}\label{maths_linearised_shear_coordinates}
	&(\partial_t^{\prime} + \bar{v}_j \partial^{\prime}_j) \delta v_i + (\delta v_j \partial_j^{\prime} - a \bar{v}_x \partial_y^{\prime})\bar{v}_i + \dot{a} \bar{v}_x \delta_{i2}  \nonumber \\
	&\quad \quad = -\partial_i^{\prime} \delta P + a \delta_{i1}\partial_y^{\prime}\bar{P} + \nu(\Delta^{\prime} \delta v_i - 2a \partial_x^{\prime} \partial_y^{\prime} \bar{v}_i) \nonumber \\
	&\quad\quad\quad - 2\Omega ( \delta_{i2}\delta v_x - \delta_{i1}\delta v_y) \,, \nonumber \\
	&\partial_i^{\prime} \delta v_i - a \partial_y^{\prime} \bar{v}_x = 0  \,,
\end{align}	
which is equivalent to equation~21 in \cite{ogilvie_interaction_2012}, but now incorporates rotation. Next, we use the method of multiple scales and define the fast time variable that represents the rapid nature of the shear compared to the convective flow, $T^\prime = t^\prime/\epsilon$, where $\epsilon \ll 1$.
In this context, the basic (convective) flow then has the associated timescale $t^\prime$.
We pose the following asymptotic expansions
\begin{gather}
	\delta v_i = \delta v_{i0} + \epsilon \delta v_{i1} + \dots,  \\
	\delta P = \epsilon^{-1} (\delta P_0 + \epsilon \delta P_1 + \dots),  
\end{gather}
and bring in the rotation rate at order\footnote{Another useful order at which to bring in the rotation rate would be $\Omega = \epsilon^{-1}\Omega$. This would imply that $\omega {\sim} \Omega \gg \omega_c$, which is relevant to some tidal systems. In that case the Coriolis force enters the leading-order perturbation equations, and the perturbed flow can no longer be written down directly in terms of the shear. The analysis remains possible in principle but is considerably more involved, and we defer it to future work.}
\begin{align}
	\Omega = \epsilon^0 \Omega \,.
\end{align}
With these definitions, we have
\begin{align}
	\omega  \gg \omega_c {\sim} \Omega\,, 
\end{align}
which implies that the tidal shear has a much shorter timescale than either the rotational or convective turnover periods (which are similar to one another).

Upon applying our asymptotic expansions and fast time variable definition to equations~\ref{maths_linearised_shear_coordinates}, we recover equations 24 and 25 in \cite{ogilvie_interaction_2012} at (leading) order $\mathcal{O}(\epsilon^{-1})$. As such, the effects of rotation do not enter the system at this order. Thus, we can immediately write the leading order linearized shear stress 
\begin{align}
	\delta R_{xy0} = \langle \bar{v}_x \delta v_{y0} + \delta v_{x0} \bar{v}_y \rangle,
\end{align}
and so we can obtain
\begin{align}\label{maths_leading_order_Reynolds_stress}
	\partial_T^{\prime} (-\delta R_{xy0}) 
	=&\dot{a}\langle \bar{v}_x^2 -2 \bar{v}_x \partial_y^{\prime}\partial_y^{\prime} \Delta^{\prime -1} \bar{v}_x -2 \bar{v}_y \partial_x^{\prime} \partial_y^{\prime} \Delta^{\prime -1} \bar{v}_x  \rangle  \nonumber \\
	=& \dot{a} \mathcal{G}_0\,,
\end{align}
as found in \cite{ogilvie_interaction_2012}.
This means that the introduction of rotation does not affect the ideal (inviscid) elastic response for fast tides.

The next order, $\mathcal{O}(\epsilon^{0})$, which is necessary to obtain the effective viscosity, can be obtained from equations~\ref{maths_linearised_shear_coordinates}
as
\begin{subequations}\label{maths_first_order_equations}
\begin{align}
	&\partial^{\prime}_T \delta v_{i1} +(\partial^{\prime}_t + \bar{v}_j \partial^{\prime}_j) \delta v_{i0} + (\delta v_{j0}\partial^{\prime}_j - a \bar{v}_x \partial_y^{\prime})\bar{v}_i \nonumber \\
	&\quad \quad = - \partial^{\prime}_i \delta P_1 + a\delta_{i1}\partial^{\prime}_y \bar{P} + \nu(\Delta^{\prime} \delta v_{i0} - 2 a \partial^{\prime}_x \partial^{\prime}_y \bar{v}_i)  \nonumber \\
	& \quad \quad-2\Omega  ( \delta_{i2}\delta v_{x0} - \delta_{i1}\delta v_{y0}  ), \label{maths_first_order_equations_momentum} \\
	&\partial_i^{\prime} \delta v_{i1} = 0 \label{maths_first_order_equations_continuity} \,.
\end{align}	
\end{subequations}
This is the equivalent of equation~32 in \cite{ogilvie_interaction_2012} that now fully incorporates rotation, with the only differences being the term featuring $\Omega$ and the rotational pressure in equation~\ref{maths_poisson_pressure}. 
By applying $\partial_i^\prime$ to equation~\ref{maths_first_order_equations_momentum} and making use of the continuity equation (equation~\ref{maths_first_order_equations_continuity}), we can obtain the Poisson equation for $\delta P_1$ as
\begin{align}
	\Delta^{\prime}\delta P_1 
	=&  -a (\partial^{\prime}_t + \bar{v}_j  \partial^{\prime}_j ) \partial^{\prime}_y \bar{v}_x 
	- 2 ( \partial^{\prime}_i \bar{v}_j)(\partial^{\prime}_j \delta v_{i0})	\nonumber \\	
	& + a (\partial^{\prime}_i \bar{v}_x) (\partial^{\prime}_y \bar{v}_i) 
	+a \partial^{\prime}_x \partial^{\prime}_y \bar{P} 
	+ a \nu \Delta^{\prime} \partial^{\prime}_y \bar{v}_x \nonumber \\
	& -2\Omega  \partial^{\prime}_i ( \delta_{i2}\delta v_{x0} - \delta_{i1}\delta v_{y0}  ) \label{maths_first_order_pressure}
	\,,
\end{align}
which, along with equation~\ref{maths_poisson_pressure}, is to be used to eliminate the pressure in what follows.

The linearised Reynolds stress at $\mathcal{O}(\epsilon^{0})$ is 
\begin{align}
	-\delta R_{xy1} = -\langle \bar{v}_x \delta v_{y1} + \delta v_{x1} \bar{v}_y \rangle, 
\end{align}	
which satisfies
\begin{align}
	\partial^{\prime}_T (- \delta R_{xy1}) = -\langle \bar{v}_x \partial^{\prime}_T \delta v_{y1} + \bar{v}_y \partial^{\prime}_T\delta v_{x1}  \rangle \,.
\end{align}	
Using equations~\ref{maths_first_order_equations} we can write this as
\begin{align}
	\partial^{\prime}_T (- \delta R_{xy1}) 
	=& \langle \bar{v}_y(\partial^{\prime}_t + \bar{v}_j \partial^{\prime}_j) \delta v_{x0} + \bar{v}_x(\partial^{\prime}_t + \bar{v}_j \partial^{\prime}_j) \delta v_{y0}   \nonumber \\
	& + \bar{v}_y(\delta v_{j0}\partial^{\prime}_j - a \bar{v}_x \partial_y^{\prime})\bar{v}_x \nonumber \\
	&+ \bar{v}_x(\delta v_{j0}\partial^{\prime}_j - a \bar{v}_x \partial_y^{\prime})\bar{v}_y \nonumber \\
	& + (\bar{v}_y \partial^{\prime}_x + \bar{v}_x \partial^{\prime}_y) \delta P_1   - a \bar{v}_y\partial^{\prime}_y \bar{P} \nonumber \\
	& - \nu \bar{v}_y(\Delta^{\prime} \delta v_{x0} - 2 a \partial^{\prime}_x \partial^{\prime}_y \bar{v}_x) \nonumber \\
	& - \nu \bar{v}_x(\Delta^{\prime} \delta v_{y0} - 2 a \partial^{\prime}_x \partial^{\prime}_y \bar{v}_y) \nonumber \\
	&  +  2\Omega \bar{v}_x \delta v_{x0}     -  2\Omega \bar{v}_y \delta v_{y0}
	\rangle \,.
\end{align}	
This is the same\footnote{Apart from correcting a sign error that was spotted by \cite{braviner_stellar_2015}.} as that obtained by \cite{ogilvie_interaction_2012} (the unnumbered equation immediately following their equation 33) except that it has two extra terms that contain $\Omega$. Of course, there will be extra terms involving the rotation that will appear when we use equations~\ref{maths_poisson_pressure} and \ref{maths_first_order_pressure} to eliminate the pressure terms.
We can eliminate pressure terms using equations~\ref{maths_poisson_pressure} and \ref{maths_first_order_pressure}, differentiate with respect to the fast time $\partial^\prime_T$, substitute for $\partial^{\prime}_T \delta v_{i0}$, which can be obtained from the leading order linearised equations, and rearrange to obtain
\begin{align}
\label{d2tRxy}
	\partial_T^{\prime 2}(-\delta R_{xy1}) =& -\dot{a} \left(\mathcal{G}_1 +\mathcal{G}_1^{r}\right) \,.
\end{align}
Here, $\mathcal{G}_1$ is as defined in \cite{ogilvie_interaction_2012} and $\mathcal{G}_1^{r}$ is a new term that represents the modification due to the addition of rotation, which is defined as 
\begin{align}\label{maths_asymptotics_Grotation}
\mathcal{G}_1^{r} = \Bigg\langle 
&-4\Omega \bar{v}_x \Delta^{\prime -1} \partial^{\prime}_x \partial^{\prime}_y \bar{v}_x   \nonumber \\
& + 4\Omega \bar{v}_y \Delta^{\prime -1} \partial^{\prime}_y \partial^{\prime}_y \bar{v}_x \nonumber \\
& - 2\Omega \bar{v}_x \bar{v}_y \nonumber \\
& 	+ 2\Omega   (\bar{v}_y \partial^{\prime}_x + \bar{v}_x \partial^{\prime}_y) \Delta^{\prime-1} \partial^{\prime}_x   \bar{v}_x  \nonumber \\
& -2 \Omega   \bar{v}_y \Delta^{\prime -1}\partial_y^{\prime} \Big(\partial_y^{\prime} \bar{v}_x -\partial_x^{\prime}  \bar{v}_y  \Big) \nonumber \\
& -2 \Omega [ \Delta^{\prime-2}\partial^{\prime}_x \partial^{\prime}_y (\partial^{\prime}_x \bar{v}_y+\partial^{\prime}_y \bar{v}_x)] \Big( \partial^{\prime}_y \bar{v}_x - \partial^{\prime}_x \bar{v}_y \Big)
\Bigg\rangle  \,.  
\end{align}

As we highlighted earlier we have been able to separate the additional rotational terms from the original expressions derived by \cite{ogilvie_interaction_2012}. Similarly, \citetalias{duguid_tidal_2020}\footnote{The reporting of $\mathcal{G}_1^\theta$ in \citetalias{duguid_tidal_2020} contains a typographic sign error. It should be that $\mathcal{G}_1^\theta = \langle \bar{v}_y \Delta^{\prime -1}\partial_y^{\prime}\partial_z^{\prime} \theta + [\Delta^{\prime -1} (\partial_y^{\prime} \bar{v}_x + \partial_x^{\prime} \bar{v}_y)] (  \Delta^{\prime -1}\partial_x^{\prime} \partial_y^{\prime} \partial_z^{\prime} \theta)   \rangle$.} found that the inclusion of thermal effects resulted in an additional contribution $\mathcal{G}_1^\theta$ in Eq.~\ref{d2tRxy}. As such, if we wish to include the effects of rotation and buoyancy forces together, we can combine these additional terms to obtain
\begin{align}
	\partial_T^{\prime 2}(-\delta R_{xy1}) =& -\dot{a} \left(\mathcal{G}_1 +\mathcal{G}_1^{r}+ \mathcal{G}_1^\theta\right) \nonumber \\
	=& -\dot{a} \mathcal{G}_1^\ast \,.\label{maths_asymptotic_theory}
\end{align}

Following \cite{ogilvie_interaction_2012} we consider an arbitrary complex shear 
\begin{align}
	a = e^{-i \omega t'} = e^{-iT'}
\end{align} 
and integrate equations~\ref{maths_leading_order_Reynolds_stress} and \ref{maths_asymptotic_theory} to obtain the full Reynolds stress as
\begin{align}
	\delta R_{xy} =&{} \delta R_{xy0} + \epsilon\,\delta R_{xy1} + \mathcal{O}(\epsilon^{2}) \nonumber \\
	=&{} - a \left( \mathcal{G}_0 - \frac{i}{\omega} \mathcal{G}_1^\ast + \mathcal{O}(\epsilon^{2})  \right)
\end{align}
where the second term represents the out of phase response of the forcing due to dissipation.  
Determining the effective viscosity from this requires equating the mean rate at which the shear does work on the flow to the energy dissipated by (an effective) viscosity
\begin{align}
	\nu_E \left( \dfrac{\text{d} a}{\text{d}t^\prime} \right)^2 =&{} - \dfrac{\text{d} a}{\text{d}t^\prime} \epsilon \delta R_{xy1} \\
\implies \nu_E =&{} \frac{1}{\omega^2} \mathcal{G}_1^\ast
\end{align}
as in \cite{ogilvie_interaction_2012}.
As with the thermal term included from \citetalias{duguid_tidal_2020}, the additional $\mathcal{G}$ term is not itself a function of the shear frequency. 
Hence, this analysis demonstrates that the inclusion of rotation should not alter the $\omega^{-2}$ scaling of the effective viscosity with shear frequency for a fixed rotation rate. 
This corroborates our analysis of simulations presented in \S~\ref{section_rotation_dependence}, where we have found that only the intermediate regime scaling exponent, which is not explored by this asymptotic theory, is substantially influenced by rotation.
This is an important result because it means that tides that are fast compared with both the convective turnover and rotation rates ($\omega \gg \omega_c, \Omega$) should always have $\nu_E\propto \omega^{-2}$, in agreement with the scaling analyses in \cite{devries_tidal_2023} and \cite{fuller_excitation_2026}, and the numerical results of \cite{devries_tidal_2023}.

The asymptotic theory has been quantitatively validated against simulations, with details of the comparisons given in Appendix~\ref{appendix_testing_asymptotics}.
These tests also allow us to assess the rotational contribution $\mathcal{G}_1^{r}$, which is non-zero in all of our rotating test cases.
In fact, we have observed that the magnitude of $\mathcal{G}_1^{r}$ can be comparable to, or exceed, that of $\mathcal{G}_1$ and $\mathcal{G}_1^{\theta}$, although in summation significant cancellation occurs.
Neglecting $\mathcal{G}_1^{r}$ recovers the assumption made by \cite{devries_tidal_2023} and \cite{fuller_excitation_2026} that rotation influences the effective viscosity only through its influence on the convection, and not through the tide-convection interaction itself. 
However, the presence of $\mathcal{G}_1^{r}$ demonstrates that rotation also modifies the interaction directly, beyond its influence on the convection.
Since $\mathcal{G}_1^{r}$ is independent of the shear frequency in this regime, this modification affects only the pre-factor of the effective viscosity, which was taken to be independent of rotation in these previous works, while the $\omega^{-2}$ scaling is retained.

\section{Conclusions}\label{section_conclusions}

We have studied interactions between large-scale oscillatory tidal flows and rotating convection. 
Our motivation was to further understand the dissipation of equilibrium tides in stars and planets, which are typically thought to be damped by a turbulent viscosity arising from their interaction with the convection.
Motivated by the findings of \cite{devries_tidal_2023}, we have explored how the influence of rotation fundamentally affects the interaction between tidal flows and convection, beyond just how rotation influences the convection itself.
In the process, we performed a large set of hydrodynamical simulations using a local Cartesian model of rotating Rayleigh-B\'{e}nard convection to study its interaction with an oscillatory shear flow representing the equilibrium tide. We have built upon our prior studies in \citet{duguid_tidal_2020,duguid_convective_2020} to explore the influence of rotation on this interaction in detail \citep[using a different model and with a different focus to][]{devries_tidal_2023}. 
To interpret our numerical results, we have also developed an asymptotic theory for the interaction between tides and rotating convection for fast tides, which has built upon \citet{ogilvie_interaction_2012} and \citet{duguid_tidal_2020}.

We robustly find that in the high-frequency (fast tides) regime, in which the tidal frequency $\omega$ is much larger than the dominant convective frequency $\omega_c$, the effective viscosity describing the interaction scales as $\nu_E\propto(\omega_c/\omega)^2$, with a scaling exponent that is independent of the rotation rate.
This is the same scaling law for fast tides that was proposed using phenomenological arguments (without rotation) by \citet{goldreich_turbulent_1977}, although we do not believe that their physical arguments can explain our results (see \citealt{duguid_convective_2020,fuller_excitation_2026}). 
This scaling law was obtained in our asymptotic analysis, as well as in our detailed numerical simulations of rotating convection spanning a wide range of tidal frequencies for various Ekman numbers. 
This is also consistent with the numerical results of \citet{devries_tidal_2023} for rapidly rotating convection outside the linear tides regime (where the tidal amplitude is large enough to excite the so called elliptical instability) as well as the scaling arguments of \citet{devries_tidal_2023} and \cite{fuller_excitation_2026}.
In the high frequency regime, we also find evidence for a resonant effect when the scaled shear frequency is twice the scaled rotational frequency, $\omega / \omega_c {\sim} 2\Omega/\omega_c$, where the effective viscosity is reduced. 
This suggests that inertial waves can be indirectly excited by the interaction, even when they are not excited directly by the tidal forcing in our particular simulations.

We have also obtained an intermediate frequency regime for $\omega/\omega_c\in [10^{-2},O(1)]$ with $\nu_E\propto (\omega/\omega_c)^{n_\mathrm{int}}$, where $n_\mathrm{int}\in[-1,-0.5]$ is found to depend on rotation rate $\Omega$, and was found to take the value -0.5 in the non-rotating case \citep{duguid_convective_2020}. This is broadly compatible with the range of values found in the global numerical simulations of \citet{vidal_turbulent_2020} and \citet{vidal_efficiency_2020} (that modelled a spherical non-rotating or slowly-rotating star or planet). 
We did not observe any resonant behaviour in the intermediate frequency regime for the parameters we have explored, unlike  for the high frequency regime.

We have also explored the rotational dependence of the interaction between tidal flows and rotating convection beyond just the modification of the convective velocities and length-scales (and corresponding mixing-length turbulent viscosity magnitude) by rotation.
From our simulations in the high frequency regime, there are indications that the interaction between the tidal and convective flows may also depend on rotation. 
This dependency is manifested as a partition in the effective viscosities of non-/slowly and rapidly rotating cases with more rapidly rotating cases sitting on a lower effective viscosity branch than that of the non-/slowly rotating cases. 
This is consistent with our asymptotic analysis, which shows that rotation modifies the interaction directly through the additional term $\mathcal{G}_1^{r}$, altering the pre-factor of the effective viscosity, which has until now been assumed to be independent of rotation.
Importantly, however, the $\omega^{-2}$ scaling is retained.
It would be informative to determine whether this partitioning is retained in more turbulent simulations where more convective modes exist, or if this is a feature of our simulations with finite convective supercriticalities (modest Rayleigh numbers). 
In the intermediate frequency regime, we also observed a tenuous rotational dependence of the interaction.
As with the high frequency regime, the (general) trend is towards more rapidly rotating cases having smaller effective viscosities than the non-/slowly rotating cases.

The local model we have employed enables a wider parameter survey and more straightforward analysis than global studies. 
It is possible that in stellar or planetary applications, since these bodies all rotate to some extent, the various parameter regimes we have identified would exist in different locations within the convective zones of these bodies. 
Our results feature regions of parameter space with both enhanced and suppressed effective viscosities with faster rotation. 
As such, for any given problem, it is unclear if the inclusion of rotation will provide a net increase or decrease in the estimated turbulent dissipation of equilibrium tides from that of the non-rotating results without carefully applying these results in stellar models (which is outside the scope of this article).
Furthermore, our Boussinesq model neglects stratification.
In stars and planets, convection zones typically span many scale heights and the tidal flow varies with depth across the convection zone.
To our knowledge, the only study to have isolated the interaction between a vertically varying tidal shear flow and stratified convection in an idealised setting is that of \citet{penev_direct_2009}, using anelastic simulations, although over a narrow range of shear frequencies.
Revisiting this problem with a vertically varying tidal flow in either an idealised stratified or Boussinesq model would be valuable.

Two articles have recently appeared on arXiv on the tide-convection interaction while we were revising the draft of this one \citep{TMB2026,ZL2026}, highlighting the timeliness of our study despite its fundamental nature. These works each use a different setup to ours, employing an oscillatory body force to drive a tidal flow instead of a background flow. They each adopt different convective models to ours (either a linear free surface in Boussinesq simulations, or a compressible three-layer model in which a convective layer is sandwiched between two stable layers), making a direct comparison between our works difficult. Both of these papers claim that using a body force may lead to different results than employing a background flow and also that their results suggest that the effective viscosity describing the tide-convection interaction appears not to drop off rapidly for fast tides. We have an article in preparation that will address these points in depth, in which we will demonstrate that when simulations of the tide-convection interaction are carefully analysed, energy exchanges obtained using either a body force or a background flow are compatible with one another, and that the tide-convection interaction is described by a frequency-dependent effective viscosity just like the one found by \citet{duguid_convective_2020} in both cases. Another issue raised in one of these articles is the possibility for more turbulent convection to behave differently, particularly if there is a sufficient range of relevant frequencies in the inertial range. This will always remain a possibility, but this criticism does not appear to be supported by the existing data. In particular, this issue was explored in \citet{duguid_convective_2020}, where we obtained an apparently diffusion-free profile of $\nu_E$ (when normalised by the convective velocity and lengthscale) that was insensitive to the Rayleigh number (how strongly convection is driven) over the range of parameters explored. Nevertheless, this is an important aspect worth exploring further.

The astrophysical conclusions of our work are that our simulations and asymptotic analysis support the picture presented by \citet{duguid_convective_2020}, \citet{barker_tidal_2020}, \citet{de_vries_interactions_2023} and \citet{Lazovik2024}. 
That is, in giant planets and main-sequence stars, the quadratic reduction of $\nu_E$ with frequency for fast tides suggests that equilibrium tides are not efficiently damped by turbulent convection in these bodies in most scenarios. 
This is in good agreement with recent observational statistics of hot Jupiters \citep{hu_are_2026}.
On the other hand, equilibrium tide damping by turbulent convection is likely to be very important in evolved giant stars, including for orbital circularisation and for the survival of the Earth \citep[e.g.][]{Dewberry2025,Esseld2026}. The variation in $\nu_E$ in this regime could therefore have important observational consequences that should be explored further.

\section*{Acknowledgements}
CDD was supported by EPSRC CDT in Fluid Dynamics EP/L01615X/1, a Research Project Grant from the Leverhulme Trust (RPG-2020-109), STFC grant ST/X001083/1, and a Durham University Willmore Fellowship. CDD would also like to thank Sonny Burrell for assisting with issues relating to Snoopy and Nils de Vries for useful discussions.   
AJB was supported by STFC grants ST/R00059X/1, ST/S000275/1, ST/W000873/1 and UKRI1179, and in the very earliest stages by the Leverhulme Trust through the award of an Early Career Fellowship. 
CAJ was supported by STFC grant ST/N000765/1. 
LKC gratefully acknowledges support from the STFC (ST/X001083/1,
ST/Y002296/1).
This work was undertaken on ARC1, ARC2 and ARC3, part of the High Performance Computing facilities at the University of Leeds, UK. 
Some simulations were also  performed using the UKMHD1 allocation on the DiRAC Data Intensive service at Leicester, operated by the University of Leicester IT Services, which forms part of the STFC DiRAC HPC Facility (www.dirac.ac.uk). The equipment was funded by BEIS capital funding via STFC capital grants ST/K000373/1 and ST/R002363/1 and STFC DiRAC Operations grant ST/R001014/1. DiRAC is part of the National e-Infrastructure.
This work has made use of the Hamilton HPC Service of Durham University. Finally, we would like to thank the reviewer, Jim Fuller, for a constructive and timely review.

\section*{Data Availability}
The data underlying this article will be shared on reasonable request to the corresponding author.


\bibliographystyle{mnras}
\bibliography{mybib.bib} 

\appendix
\section{Exploring cases with a larger supercriticality}\label{appendix_largerR}

\begin{figure} 
	\begin{center}
		\includegraphics[width=0.98\columnwidth]{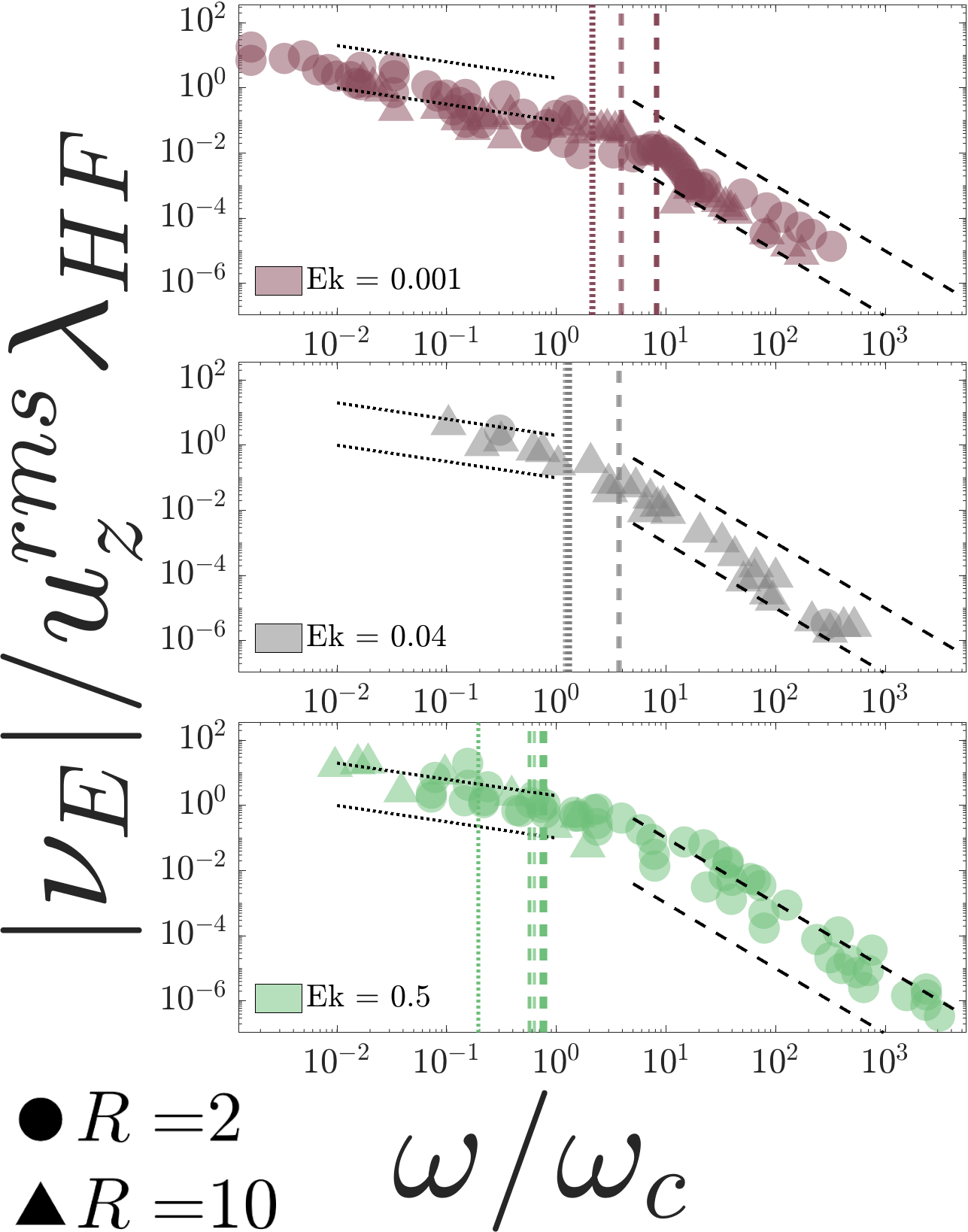}
		\caption{Plots of the scaled effective viscosity as a function of the scaled shear frequency as in Fig.~\ref{figure_omega_dependence} but with supercriticalities of $R\in\{2,10\}$ as denoted by the legend. Vertical lines represent the scaled rotational frequency $\Omega/\omega_c$ of the simulations with dashed for $R=2$ and dotted for $R=10$. Note that the middle plot with $\mathrm{Ek}= 0.04$ has no equivalent in  Fig.~\ref{figure_omega_dependence}. }
		\label{fig_larger_R}
	\end{center}
\end{figure}

In Fig.~\ref{fig_larger_R} we compare cases with $R=2$ with cases with $R=10$ for Ekman numbers of $\mathrm{Ek} \in \{0.001, 0.04, 0.5\}$. 
The former and latter of these can be compared with the results of Fig.~\ref{figure_omega_dependence}.
Included in these plots are vertical dashed (dotted) lines that denote the scaled rotating frequency $\Omega/\omega_c$ for $R=2$ ($R=10$). 
Since this scaled rotational frequency is itself a function of $R$ (through the convective velocity), comparisons between regimes cannot be cleanly performed between different supercriticalities. 
However, comparisons between different supercriticalities can demonstrate the robustness of our chosen scaling of the effective viscosity.

Fig.~\ref{fig_larger_R} demonstrates that with our adopted scaling both supercriticalities follow similar trends, as well as possessing similar amplitudes. 
This agrees with the results of \citetalias{duguid_convective_2020}, where we found that by making the appropriate scaling to the shear frequency and the effective viscosity, the scaling of the effective viscosity was found to be independent of $R$.

\section{Domain size dependence}\label{appendix_domain_size}

In \citetalias{duguid_convective_2020} it was found that the domain size affected the effective viscosity in the intermediate (and low) frequency regime when it was insufficient to adequately resolve the dominant length-scales of convection. 
On the other hand, the domain size was found to be less important for high frequencies. 
Furthermore, in rotating Boussinesq convection, it is typical to use domain sizes $L_x = L_y\geq 6l$ (where $l$ is the fastest growing mode) in order to resolve some aspects of convection \citep[e.g.][]{Sprague2006,SchmitzTilgner2009,SchmitzTilgner2010,Julien2012}.
In our simulation set, we have adopted domain sizes of $L_x = L_y \approx 2l$ for small Ekman numbers $\mathrm{Ek} \leq 0.1$ over all frequencies, while for larger Ekman numbers $\mathrm{Ek} > 0.1$ we have used $L_x = L_y \approx 2l$ for the high frequency regime but much larger larger domains for the intermediate frequency regime.
While the smaller domain size adopted here may influence some aspects of the resulting convection, we are primarily concerned with the effective viscosity arising from the interaction between the shear and the convection. 
As such, as long as the effective viscosity is independent of the domain size, our domain can be considered to be adequate for our purposes.
In the following sections, we demonstrate the convergence of the effective viscosity, first for smaller Ekman numbers $\mathrm{Ek} \leq 0.1$ and then for the larger Ekman numbers $\mathrm{Ek} > 0.1$.

\begin{figure*}
	\includegraphics[width=2\columnwidth]{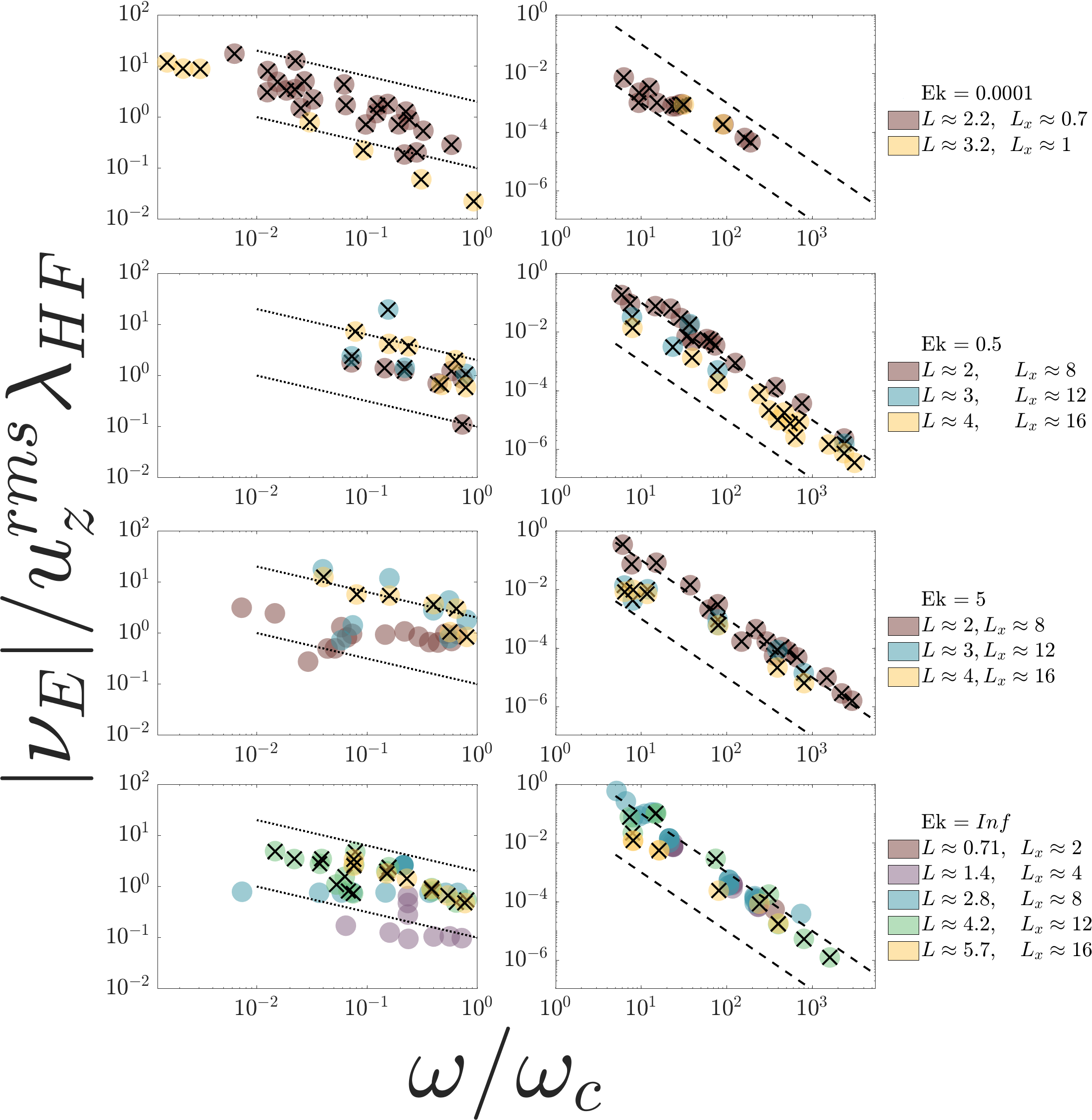}
	\caption{The effective viscosity as a function of the scaled shear frequency for the intermediate (left) and high (right) frequency regimes, where each row shows a different Ekman number as denoted by the legend. For each Ekman number various domain sizes are explored with the multiple of the wavelength for the fastest growing mode $L$ and the actual domain size $L_x$ denoted in the legend (noting that $L_x = L_y$). Power law guidelines are included as in Fig.~\ref{figure_omega_dependence} and \ref{figure_rotation_dependence}. Cases marked with a cross are included in our analysis throughout this paper while unmarked ones are cases that are excluded due to not being converged with respect to domain size.}
	\label{figure_domain_size}
\end{figure*}

In Fig.~\ref{figure_domain_size} we plot the scaled effective viscosity as a function of the scaled shear frequency for various Ekman numbers.
We focus primarily on the larger Ekman number cases where we would expect the length-scale of the convective motions to be larger.
Also included are the non-rotating cases of \citetalias{duguid_convective_2020} that have been analysed in the present work, but also included are those cases from \citetalias{duguid_convective_2020} that can be considered not to have converged with respect to the domain size for reference.
We have performed simulations in addition to those detailed in Appendix~\ref{appendix_simulation_parameters} that have various domain sizes.
The domain sizes are reported within the legend of Fig.~\ref{figure_domain_size} and include the multiple of the critical wavelength for the onset of instability, $L = L_x / l$ (where $l$ is the fastest growing mode for the given parameters).
It is worth noting that as described in \citetalias{duguid_convective_2020}, the domain size required for convergent behaviour for a given choice of convective parameters was not the same within the high and intermediate frequency regimes.
Indeed, \citetalias{duguid_convective_2020} found that, for $R=2$, domain sizes of $L_x$ were converged within the high frequency regime but the intermediate frequency regime required domain sizes of  $L_x > 12$.
As such, the results in Fig.~\ref{figure_domain_size} are partitioned into the high frequency regime, and the combination of the intermediate and low frequency regimes, using the power law guidelines for these regimes.
Simulations that have been used in the analysis of the present work are highlighted with an X symbol in Fig.~\ref{figure_domain_size}, while those that have not been marked have been neglected due to being considered as not to have converged.

Consider first the intermediate frequency regime. 
We can see that for $10^{-4} <$ Ek $\leqslant 0.5$, domain sizes with $L \geqslant 2$ are sufficient for resolving the intermediate frequency regime. 
For Ek $= 10^{-4}$, there is some dependence of the magnitude of the effective viscosity on the domain size in this regime, with the larger domain giving smaller values.
In contrast, for the $\mathrm{Ek} = 5$ case we can see that for $L=2$ the intermediate frequency regime is somewhat flat while $L > 2$ features more frequency dependence of the effective viscosity.
Both the $L=2$ and $L=3$ cases have features at $\omega/\omega_c \approx 3\times10^{-2}$ which are absent from the $L=4$ simulations.
As such, for $\mathrm{Ek} = 5$, we consider simulations with $L=4$ to be suitably converged for the effective viscosity.
The non-rotating results are repeated from \citetalias{duguid_convective_2020}, and so we do not discuss them further here except to note that for these comparative cases we have used only the $L \geq 12$ simulations for all shear frequencies.

Now consider the high frequency regime. 
It can be seen that for all Ekman numbers considered, all domain sizes result in the same $-2$ power law behaviour for the effective viscosity. 
This is consistent with the findings of \citetalias{duguid_convective_2020}.
When $\mathrm{Ek} = 0.5$ there are hints of a weak amplitude dependence on the box size. 
However, this is not consistent for all Ekman numbers and does not adversely change the frequency dependencies or transition regions that are the main focus of our results.
Given this result, we use all simulations with $L \geq 2$ in this regime, with the exception of the non-rotating cases that have larger box sizes.

\section{Quantitative comparisons between asymptotic theory and simulation}\label{appendix_testing_asymptotics}

Quantitative comparisons between the asymptotic theory and simulations we have presented are non-trivial due to the unsteady underlying convective flow.
As such, we performed a set of laminar (low convective criticality) simulations that result in approximately steady convective flows.
This set of test cases are detailed in Table~\ref{table_asymptoyic_test_cases}.
Two non-rotating cases from \citetalias{duguid_tidal_2020} (one of an $x$-aligned roll and one of a $y$-aligned roll) are included to demonstrate that the non-rotating results are unchanged by inclusion of the additional rotation term in the asymptotic analysis.
The purpose of this is specifically a validation of the implementation of the analysis as it is clear from equations~\ref{maths_asymptotics_Grotation} and \ref{maths_asymptotic_theory} that $\Omega = 0 \implies \mathcal{G}_1^r = 0$.

\begin{table}
\begin{center}
\begin{tabular}{cccccccc}
 $R$   & Ra       	& Ro        & Ekman & $\omega$ & $\Omega$ & $\omega/\omega_c$ & $L_x=L_y$     \\ \hline\hline
 $2$   & $1315$   	& $\infty$  & $\infty$     & 1000  & 0     & 90 & 2      \\
 $2$   & $1315$   	& $\infty$  & $\infty$     & 1000  & 0     & 90 & 2      \\\hline
 $1.1$ ${}^\ast$ & $908$ 		& 3.015 	& 0.1   & 1000  & 5     & 234 & 3.4261 \\
 $1.2$ ${}^\dagger$& $991$ 		& 3.15 		& 0.1   & 1000  & 5     & 158 & 3.4261 \\
 $1.1$ & $5914$ 	& 0.77 		& 0.01  & 1000  & 50    & 147 & 1.5595 \\
 $1.2$ & $6452$ 	& 0.8 		& 0.01  & 1000  & 50    & 100 & 1.5595
\end{tabular}
  \caption{Test cases for the asymptotic theory. The first two are non-rotating cases from \citetalias{duguid_tidal_2020}, the latter four are rotating cases specifically for testing the theory we have developed in this paper. Note that in the non-rotating cases the size of the domain is smaller than the dominant length-scale from linear theory. For the rotating cases the domain size is equal to the dominant length-scale from linear theory. We highlight one case with ${}^\ast$ which we will demonstrate the methodology for below.}
  \label{table_asymptoyic_test_cases}
	\end{center}
\end{table}

\begin{figure} 
	\begin{center}
		\includegraphics[width=0.98\columnwidth]{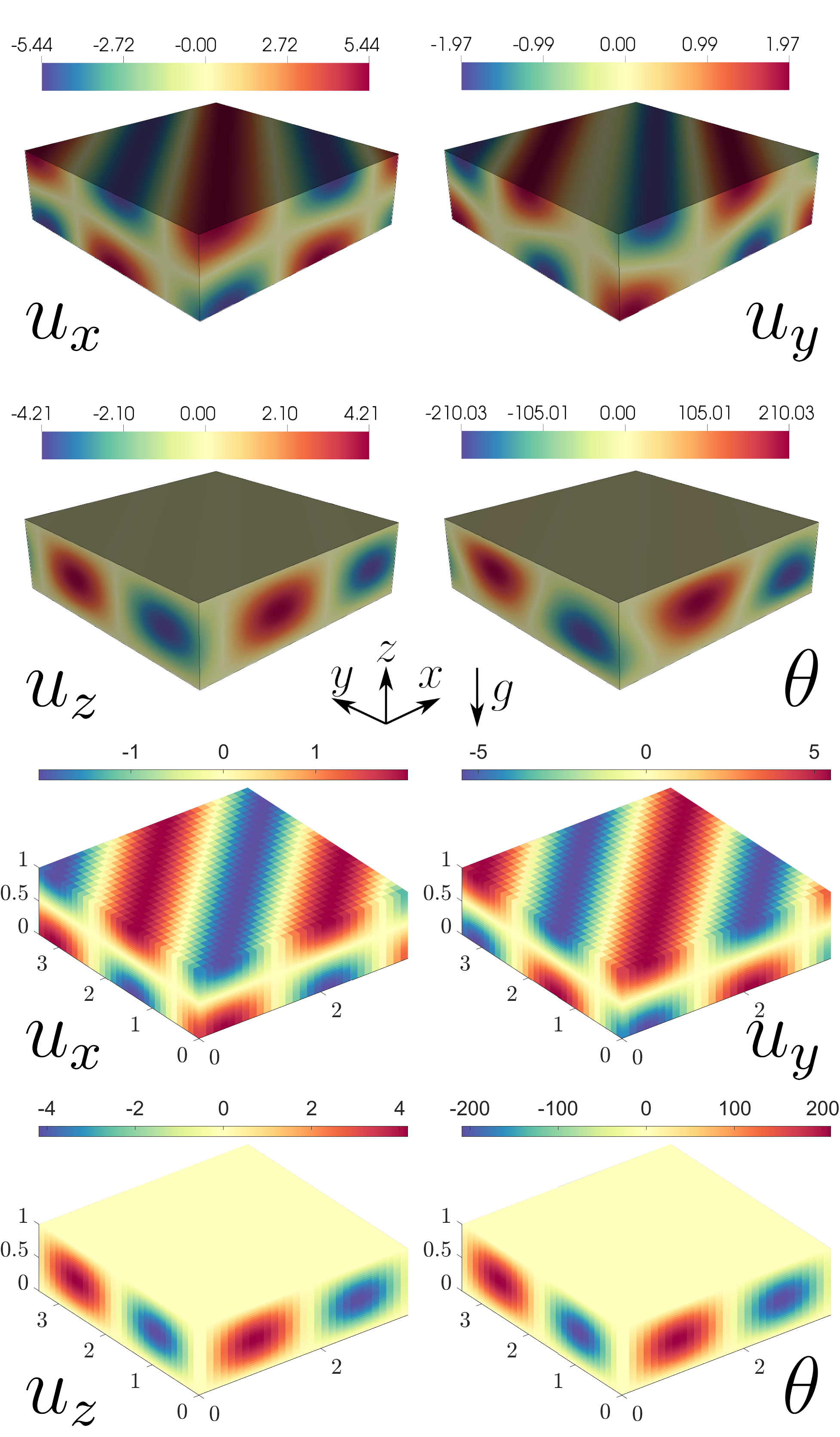}
		\caption{Flow and temperature perturbation of our example case ${}^\ast$ from Table~\ref{table_asymptoyic_test_cases}. Top 4: from the simulations. Bottom 4: the by eye approximation to the simulation defined by eq.~\ref{maths_asymptotic_input}. }
		\label{fig_9331_flow}
	\end{center}
\end{figure}

For each simulation in Table~\ref{table_asymptoyic_test_cases} we approximate the flow and temperature perturbation of the simulation at some late time with simple trigonometric expressions that represent the structure of the linear modes.
For our example case (highlighted in Table~\ref{table_asymptoyic_test_cases} with ${}^\ast$) the flow structure from the simulations can be seen in Fig.~\ref{fig_9331_flow}.
This flow can be approximated by eye with 
\begin{align}\label{maths_asymptotic_input}
        u_x =&{} -2.0 \sin\left(  -\frac{2\pi x}{L_x}   +\frac{2\pi y}{L_y} + \frac{\pi}{2L_y} 	\right) \cos(\pi z)\,, \\
        u_y =&{} 5.5 \sin\left(  -\frac{2\pi x}{L_x} +\frac{2\pi y}{L_y} + \frac{\pi}{2L_y}	\right) \cos(\pi z)\,, \\
        u_z =&{} -4.2 \sin\left(  -\frac{2\pi x}{L_x} +\frac{2\pi y}{L_y}	\right) \sin(\pi z)\,, \\
        \theta =&{} -210 \sin\left(  -\frac{2\pi x}{L_x} +\frac{2\pi y}{L_y}	\right) \sin(\pi z)\,,
\end{align}
which can also be seen in Fig.~\ref{fig_9331_flow}.
It is important to note that this flow approximation is certainly a simplification of the real flow. 
Indeed, in our example case (${}^\ast$) we can see that $u_x$ and $u_y$ are asymmetric about the $x$-$y$ mid-plane while the approximated flow is symmetric about this plane.
Furthermore, our approximated flow contains no temporal variation while the simulated flow may have a weak time dependence.
With this in mind we highlight the (${}^\dagger$) case as being the weakest approximation of our set of tests.

Upon defining a suitable approximation to the flow and temperature perturbation in a given simulation, and inputting these expressions into the asymptotic theory, we can calculate the parts of the effective viscosity $\mathcal{G}_1/\omega^2$, $\mathcal{G}_1^{r}/\omega^2$, and $\mathcal{G}_1^\theta/\omega^2$ (from eq.~\ref{maths_asymptotic_theory}) for comparison with the evaluated $\nu_E$ from the simulations.
The results are summarised in Table~\ref{table_asymptoyic_test_results_viscosity}, where we have defined the sum of the parts as $\mathcal{G}_1^\ast/\omega^2$.
While there are some differences, we highlight that the asymptotic theory agrees with the simulations to well within an $O(1)$ factor, and it always predicts our simulation result to within an order of magnitude.
Note that this holds despite our fitting-by-eye to approximate the simulated flow and any differences are likely related to the crude approximation of the actual flow.
Indeed, we can see that the case we highlighted in Table~\ref{table_asymptoyic_test_cases} (by ${}^\dagger$) that is the least well approximated  has the most significant discrepancy between theory and simulation.
Further, the asymptotic theory is able to predict the correct sign of the effective viscosity in all cases.
The rotational contribution to the effective viscosity for these cases consistently has larger magnitude for more rapidly rotating cases, although there are still differences even between cases with the same rotation rate.
Importantly, the additional rotational term can become as dominant as the others, although in the cases we have explore the result is significant cancellation. 
It is unclear if such cancellation holds in general.

For completeness, we also report the effective elasticity $S_E$ as calculated by the methods described in \citetalias{duguid_tidal_2020} for comparison with the elastic response $\mathcal{G}_0$ from the asymptotic theory (equation~\ref{maths_leading_order_Reynolds_stress}).
We find exceptional agreement between the asymptotic theory and the simulations.
The key result here is that the inclusion of rotation into the system does not have any effect on the elastic response.

\begin{table}
\begin{center}
\begin{tabular}{ccccccc}
\multicolumn{5}{c}{Effective viscosity ($\times\,10^{-4}$)} & \multicolumn{2}{c}{Effective elasticity} \\[2pt]
 $\nu_E$           & $\mathcal{G}_1^\ast/\omega^2$ & $\mathcal{G}_1/\omega^2$       & $\mathcal{G}_1^\theta/\omega^2$     & $\mathcal{G}_1^{r}/\omega^2$     & $S_E$   & $\mathcal{G}_0$                  
\\\hline\hline
$-6.00$	& $-6.93$ & $0$      & $-6.93$  & $0$       & $-0.01$  & $0$       \\
$6.03$ 	& $5.97$  & $5.97$   & $0$      & $0$       & $30.46$  & $30.25$   \\\hline
$-0.20$	& $-0.10$ & $0.41$   & $-0.57$  & $0.06$    & $-0.39$  & $-0.52$   \\
$0.79$  & $1.38$  & $2.12$   & $-0.22$  & $-0.52$   & $4.45$   & $3.38$    \\
$2.27$ 	& $2.61$  & $1.20$   & $3.31$   & $-1.90$   & $9.55$   & $9.75$    \\
$4.13$ 	& $5.95$  & $2.59$   & $7.48$   & $-4.11$   & $19.56$  & $21.09$
\end{tabular}
  \caption{Results for the effective viscosity (calculated from equation~\ref{maths_effective_viscosity}) and effective elasticity (calculated using the methods in \citetalias{duguid_tidal_2020}) for the cases in Table~\ref{table_asymptoyic_test_cases} (in the same order). The viscosity columns are in units of $10^{-4}$; the elasticity columns are not rescaled. Note that $\mathcal{G}_1^\ast/\omega^2 =\mathcal{G}_1/\omega^2+\mathcal{G}_1^\theta/\omega^2+\mathcal{G}_1^{r}/\omega^2$.}
  \label{table_asymptoyic_test_results_viscosity}
	\end{center}
\end{table}

\section{Simulation parameters}\label{appendix_simulation_parameters}

\begin{table*}
\begin{tabular}{ccccccc}
$\mathrm{Ek}$   & $\text{Ro}$ 	& $\Omega$ & $\omega$ range 	 & $L_x=L_y$      & $\text{Ra}_c$  & number of simulations  \\ \hline\hline
$10^{-4}$ 		& 0.19478  		& 5000     & $[0.1, 60000]$      & 0.7, 1   & $1.90\times10^6$ & 51             \\
$10^{-3}$ 		& 0.42947  		& 500      & $[0.1, 20000]$      & 2       & 92224    & 62             \\
$0.005$         & 0.77896  		& 100      & $[0.1, 10000]$      & 3       & 12135    & 47             \\
$0.01$          & 1.037    		& 50       & $[0.1, 6000]$       & 4       & 5377     & 55             \\
$0.05 $         & 2.4282   		& 10       & $[0.1, 5000]$       & 6       & 1179     & 45             \\
$0.1$           & 4.0652   		& 5        & $[0.2, 5000]$       & 7       & 826.3    & 51             \\
$0.5$           & 18.24    		& 1        & $[0.1, 4000]$       & 8, 12, 16 & 665.44   & 61             \\
$5$             & 181.33   		& 0.1      & $[0.05, 4000]$      & 8, 12, 16 & 657.59   & 39             \\
$\infty$        & $\infty$      & 0        & $[0.02, 2000]$      & 12, 16   & 657.51   & 46            \\ \hline
$[4\times10^{-4},1]$        	& $[0.3,37]$      		&  $[0.5, 1250]$        & $[1, 18\times10^{3}]$      & $[2,8]$    &  -   &   56
\end{tabular}
	\caption{Table listing the sets of simulation parameters used in this study. The bottom row provides the ranges of parameters for the set of  simulations used in Fig.~\ref{figure_uzrms_lengthscale_scaling}.}
	\label{table_allsims}
\end{table*}

The simulations used for our results are detailed in Table~\ref{table_allsims}.
The majority of these simulations were performed with resolutions of $(n_x,n_y,n_z) = (128,128,128)$ with some exceptions where higher resolutions were used for larger domain sizes.

\bsp	
\label{lastpage}
\end{document}